\documentclass[aps,prb,reprint,longbibliography,superscriptaddress,nofootinbib,floatfix,secnumarabic]{revtex4-2}

\usepackage{amsmath,amssymb}
\usepackage{graphicx}
\graphicspath{{figures/}}
\usepackage{xcolor}
\definecolor{linkBlue}{rgb}{0,0.45,0.85}
\usepackage{physics}
\usepackage{computerly-math}
\usepackage{microtype}
\DeclareMicrotypeAlias{computerly}{cmr}
\DeclareMicrotypeAlias{clyoperators}{cmr}
\usepackage[pdfusetitle,bookmarksnumbered=true,colorlinks=true,allcolors=linkBlue,hyperindex=true,linktocpage=true]{hyperref}

\allowdisplaybreaks
\newcommand{\ud}{\mathrm{d}}
\newcommand{\drms}{d_{\rm rms}}
\newcommand{\Sr}{\mathcal S}

\makeatletter
\renewcommand{\thesection}{\arabic{section}}
\renewcommand{\thesubsection}{\thesection.\arabic{subsection}}
\renewcommand{\thesubsubsection}{\thesubsection.\arabic{subsubsection}}
\renewcommand{\p@subsection}{}
\renewcommand{\p@subsubsection}{}
\makeatother

\begin{document}
\title{Quantum critical flow past textured reflecting edges}
\author{Jack H. Farrell}
\email{jack.farrell@colorado.edu}
\affiliation{
    Department of Physics and Center for Theory of Quantum Matter,
    University of Colorado Boulder, Boulder, Colorado 80309, USA
}

\begin{abstract}
How does a strongly correlated fluid without well-defined quasiparticles behave in devices of finite width? To derive boundary conditions without assuming a microscopic scattering rule, we relate the drag on a weakly textured reflecting edge to fluctuations of the normal force on a straight edge. If the edge is also a mirror, measurements at different wavelengths reveal the bulk stress spectrum and the nonlocal viscosity. We calculate this response for a strongly coupled fluid using its `holographic' correspondence with a theory of classical gravity. Comparing with a kinetic Dirac fluid, we find that both recover the Stokes drag on \emph{momentum-carrying} flow for sufficiently coarse wall texture. The drag on fine ripples, however, is activated on cooling, with a holographic activation energy that can exceed the elastic scattering threshold for free Dirac carriers. Further, at charge neutrality, the \emph{incoherent} current loses nearly the same conducting width as in a classical conductor. Numerical solutions of the Einstein--Maxwell equations confirm these predictions and, further, provide a framework for simulating holographic transport in channels of arbitrary shape with more sophisticated boundary conditions, including dynamical edge modes.
\end{abstract}
\maketitle

\section{Introduction}
\label{sec:introduction}

In a clean conductor, electrons can collide with one another far more often than they lose momentum to impurities or phonons, so that on longer scales they flow as a viscous fluid~\cite{Gurzhi1963,LucasFong2018,Narozhny2022,PoliniGeim2020}. Viscous transport has now been observed in several materials~\cite{Bandurin2016,Crossno2016,Moll2016,KrishnaKumar2017}, and local probes have imaged the resulting current profiles, from Poiseuille flow to current vortices~\cite{Sulpizio2019,Ku2020,Jenkins2022,AharonVortices2022}. Because viscous flow conserves momentum in the bulk, the resistance of a clean, narrow device can be dominated by friction at its edges~\cite{LaugaBrennerStone2007,Moessner2019,Keser2021}, so that determining the appropriate hydrodynamic boundary conditions is crucial for understanding transport.

Viscous flow can arise both in a gas of frequently colliding quasiparticles and in a strongly interacting field theory without long-lived quasiparticles. The weak-coupling limit of graphene's \emph{Dirac fluid} near charge neutrality gives a scale-invariant example of the first case, with massless electrons and holes carrying momentum between collisions~\cite{Fritz2008,MullerSchmalianFritz2009,LucasFong2018}. Strongly coupled conformal field theories with a classical gravity dual provide controlled examples of the second possibility~\cite{HartnollLucasSachdev2018}. In either case, conservation laws constrain collective motion at long wavelengths, so viscosity and momentum flow keep their hydrodynamic meaning even though their microscopic origin differs~\cite{HartnollKovtunMullerSachdev2007}.

The microscopic distinction matters, however, at a wall, where kinetic theory can derive the boundary condition for the flow from a scattering rule that relates the incident and outgoing carriers~\cite{Maxwell1879,Soffer1967,DeJong1995,Raichev2022,Scaffidi2017}. In a kinetic Dirac fluid, diffuse scattering gives a slip length of order the mean free path, whereas at a nearly specular wall rough on scales finer than the thermal length $\ell_T=\hbar v/(k_{\rm B}T)$~\cite{DamleSachdev1997,SachdevQPT2011}, the slip length grows as $T^{-4}$ on cooling~\cite{Kiselev2019}. In graphene, $\ell_T$ is about $76$~nm at $100$~K for a Dirac velocity $v\approx10^6$~m/s, so roughness on an etched edge can probe the response on scales below the thermal length. How does a fluid without long-lived quasiparticles respond to the same roughness?

We answer this question for a fluid bounded by a \emph{reflecting} edge, each segment of which turns the flow back without taking up momentum along the wall. A straight edge then exerts no friction, as at a specular wall in kinetic theory, but a textured one still exerts drag because the normal force on a tilted facet has a component along the channel~\cite{Richardson1973,Jansons1988}. As in the theory of friction at liquid--solid interfaces~\cite{BocquetBarrat2013}, we express this drag through fluctuations of the normal force on the straight edge. When the edge is also a \emph{mirror}, those fluctuations follow from the normal stress in the bulk, and edges patterned at different wavelengths measure the nonlocal viscosity of the fluid, its viscosity as a function of wave number~\cite{Kiselev2020,NazaryanLevitov2024}.

\begin{figure}[t]
\centering\includegraphics[width=\linewidth]{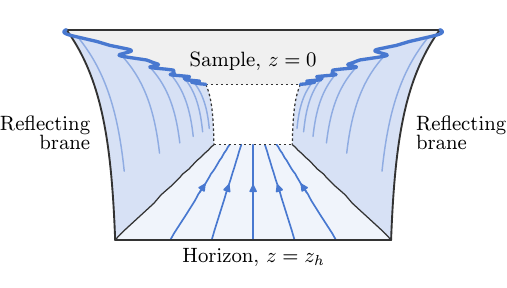}
\caption{A channel with two textured reflecting walls, viewed along its axis from inside the bulk. Branes anchored to the walls extend from the sample at $z=0$ (ceiling) to the horizon at $z=z_h$ (floor), where blue streamlines show the heat-carrying drift.}
\label{fig:schematic}
\end{figure}

To compute this response without quasiparticles at the thermal length, we turn to holography, which relates certain strongly interacting quantum field theories, at a large number $N$ of degrees of freedom per site, to classical gravity in one higher dimension~\cite{Maldacena1998,GubserKlebanovPolyakov1998,Witten1998,Zaanen2015,HartnollLucasSachdev2018}. The resulting fluids have no quasiparticles and a viscosity per unit entropy of $\hbar/(4\pi k_{\rm B})$~\cite{KovtunSonStarinets2005}, and their hydrodynamics and their response below $\ell_T$ follow from the same classical equations. Earlier holographic studies of channels and of current imaging imposed the wall as a condition on the fluid~\cite{Erdmenger2018,HuangLucas2022}, and boundary conditions for a straight edge have been derived at first order in gradients~\cite{ShigaSuzuki2026}. Here, we specify the edge microscopically instead. In the construction known as AdS/BCFT, each edge of the sample anchors a brane in the higher-dimensional spacetime~\cite{KarchRandall2001,Takayanagi2011,FujitaTakayanagiTonni2011}, and a brane without tension acts as a mirror. The thermal state is a black brane whose horizon lies about a thermal length from the sample, and steady currents dissipate on this horizon as on a viscous and Ohmic sheet~\cite{IqbalLiu2009,Donos2015,BanksDonosGauntlett2015} (Fig.~\ref{fig:schematic}). A coarse ripple reaches the horizon almost unchanged and exerts its viscous drag, whereas a ripple finer than $\ell_T$ is attenuated on the way.

On ripples coarse compared with each fluid's characteristic lengths, both the holographic fluid and a kinetic Dirac fluid at a specular edge recover the Stokes drag set by their respective viscosities. For a finer ripple of fixed wave number $k$, the drag is activated on cooling, with an activation energy that approaches $k/2$ for free Dirac carriers at a mirror because this is the least energy a carrier needs to absorb momentum $k$ elastically. In the holographic fluid, the activation energy rises through $k/2$ near $k=10T$ and continues toward $\alpha k$, with $\alpha\simeq0.67$ set by the geometry of the black brane. Within the family of Dirac edges that we consider, bound states never raise the limiting activation energy above $k/2$. Fully resolved numerical solutions~\cite{HolograpyCode} confirm the crossing and reconstruct the bulk stress spectrum to within a percent.

At charge neutrality, a temperature difference drives a drift of the fluid, which carries heat and momentum, whereas a voltage drives an incoherent current, which carries charge but no momentum~\cite{DavisonGouteraux2015,LucasCrossno2016}. Although the incoherent current feels no friction at a reflecting wall, it must still flow around the texture, and indeed we observe that the effective electrical `width' agrees with that of an Ohmic conductor in the same geometry. A rough edge therefore becomes nearly frictionless for heat on cooling, while it can remain resistive for charge. As a consequence, from neutrality, two channels whose walls differ only in the pitch of their ripples reverse the order of their resistances on cooling at fixed density, which offers a test that needs only electrical measurements.

The remainder of this paper is organized as follows. We begin by relating the drag on a weakly textured wall to fluctuations of the normal force at a straight edge (Sec.~\ref{sec:wall}). This relation lets us compute the drag from the response of a clean holographic fluid, whose channels we can also solve directly (Sec.~\ref{sec:model}). We compare the holographic fluid with a kinetic Dirac fluid, first at random walls and then at a single fine ripple on cooling (Sec.~\ref{sec:kinetic}). The charge current provides a different test of the same texture through its lost electrical width and its contribution to resistance (Sec.~\ref{sec:charge}). Simulations of channels with explicit wall textures test how far the distinction between heat and charge persists beyond weak corrugations (Sec.~\ref{sec:resolved}). We close by asking which conclusions depend on the choice of edge or on the limit of large $N$, and by discussing how to test the predictions in patterned channels and extend the model to other edges (Sec.~\ref{sec:discussion}).

\section{Drag on a textured reflecting edge}
\label{sec:wall}

To begin, we review a general observation from the theory of fluid-solid interfaces, namely, that the drag on a weakly textured wall is determined by the force fluctuations on a straight wall. This section is independent of the microscopic origin of the fluid's viscosity, and it applies to both a Dirac fluid of quasiparticles and a holographic fluid without them.

\subsection{Friction from the force on a straight wall}\label{sec:force}

We consider an infinitely long wall oriented along $\vu{x}$, displaced outward by a small height $d(x)$ of zero mean. We describe the texture statistically through the spectrum $S_d(k)$ of the height, normalized by $\int\dd{k}\,S_d(k)/(2\pi)=\langle d^2\rangle$, so that a sinusoid $a\cos kx$ contributes $\langle d^2\rangle=a^2/2$. We assume that the straight wall conserves the tangential momentum of the fluid. Let $D(x)$ denote the normal force that the fluid exerts on the wall per unit length. In a field theory defined on a manifold with boundary, $D$ is known as the displacement operator~\cite{McAvityOsborn1995,Billo2016,HerzogHuangJensen2018}, since it is the operator conjugate to the position of the boundary, so that displacing the wall by $d(x)$ changes the Hamiltonian by $-\int\dd{x}\,d(x)D(x)$ to first order.

Now let the fluid drift along the wall at a small velocity $U$. In the rest frame of the fluid, the textured wall appears as a displacement moving in the opposite direction, so its Fourier component at wave number $k$ oscillates at frequency $kU$. A source that oscillates at frequency $\omega$ is absorbed at a rate set by $\omega$ times the imaginary part of the retarded response, so if the drift is slow, the fluid dissipates energy at a rate $\Gamma U^2$ per unit length, with the friction coefficient~\cite{BocquetBarrat2013}
\begin{equation}
 \Gamma=\int\frac{\dd{k}}{2\pi}\,k^2S_d(k)\,\Sigma_D(k),
 \label{eq:drag}
\end{equation}
where
\begin{equation}
 \Sigma_D(k)=-\lim_{\omega\to0}\frac{\mathrm{Im}\,G^R_{DD}(\omega,k)}{\omega}
\end{equation}
is the dissipative slope of the retarded correlator of the force on the \emph{straight} wall, at wave number $k$ along it. The texture thus plays a role analogous to a weak lattice in the bulk, for which the rate of momentum relaxation is set by the dissipative slope of the clean density correlator at the lattice wave number~\cite{HartnollHofman2012}. For a sinusoid of peak height $a$, Eq.~\eqref{eq:drag} gives $\Gamma_k=a^2k^2\Sigma_D(k)/2$.

Balancing the friction against the viscous stress in a fluid of shear viscosity $\eta$ gives the Navier condition with slip length
\begin{equation}
 b=\frac{\eta}{\Gamma}.
 \label{eq:slip}
\end{equation}
In a channel much wider than $b$, the flow is that of a no-slip channel whose walls have been moved outward by $b$. Eq.~\eqref{eq:drag} assumes a straight wall free of tangential friction. Diffuse scattering at a straight wall would violate this assumption~\cite{Kiselev2019}, as would fields localized on the wall that break translation symmetry along it. We discuss these sources of friction in Sec.~\ref{sec:discussion}.

\subsection{Scaling at a scale-invariant edge}\label{sec:scaling}

We use units in which $\hbar=k_{\rm B}=v=1$, so that $1/T$ is the thermal length. Labelling the correlation length of the wall height $\xi$, and working at charge neutrality, we can understand the limiting behaviours of the slip length directly from Eq.~\eqref{eq:drag}. If both the fluid and the edge are scale invariant, the Ward identity for translations fixes the scaling dimension of $D$ to be $\Delta_D=3$, so that $\Sigma_D=T^3\,\hat\Sigma(k/T)$ for a dimensionless function $\hat\Sigma$. A texture with $\xi\ll1/T$ has an approximately flat height spectrum over the wave numbers at which $\hat\Sigma$ is appreciable, and as long as the remaining integral converges, Eq.~\eqref{eq:drag} gives $\Gamma\propto S_d(0)\,T^6$. Since $\eta\propto T^2$, the slip length of a fixed wall then grows on cooling as
\begin{equation}
 b\propto T^{-4}/S_d(0),
 \label{eq:short}
\end{equation}
whether or not the fluid has quasiparticles. When instead the texture is much longer than all microscopic lengths, the fluid obeys the Stokes equations with a free-traction condition on each facet. In this case, $\Sigma_D=2\eta|k|$, and the slip length is purely geometric~\cite{Richardson1973,KamrinBazantStone2010},
\begin{equation}
 b_{\rm visc}^{-1}=2\int\frac{\dd{k}}{2\pi}\,|k|^3S_d(k).
 \label{eq:visc}
\end{equation}
The interesting behaviour lies between these limits, where the texture is comparable to the thermal length and $\hat\Sigma$ departs from its viscous form.

Random and periodic walls approach these limits differently. Because a random wall with $S_d(0)>0$ contains Fourier components at arbitrarily small wave number, those components give $b\propto T^{-4}$ as the fluid cools, in any scale-invariant fluid, with a prefactor set by the force spectrum. A sinusoid transfers a single momentum $k$ along the edge and samples $\hat\Sigma$ at $k/T$. As we cool at fixed $k$, the drag follows $\hat\Sigma$ into its tail, whose decay distinguishes the fluids studied below.

\subsection{Mirrors and the stress spectrum}\label{sec:mirror}

To evaluate $\Sigma_D$, we need the response of the straight edge, which in general depends on the microscopic structure of the edge. It simplifies for an edge that we call a mirror, whose response follows from that of the unbounded fluid by the method of images. At a mirror, the fluid on the half-plane is one half of a fluid on the full plane that is symmetric under reflection across the wall. Since the force $D=T_{yy}$, with $T_{\mu\nu}$ the stress tensor of the fluid, is even under this reflection, its correlator at the wall is twice the correlator of $T_{yy}$ on a line in the full plane~\cite{Miao2019}.

A source on the wall with momentum $k$ along the edge excites every transverse momentum $p$, and we write $\mathbf q=(k,p)$ and $q=|\mathbf q|$. At fixed $\mathbf q$, stress conservation $q_iT_{ij}=\omega\pi_j$, with $\pi_j$ the momentum density, implies that only the component $T_{\perp\perp}$ transverse to $\mathbf q$ can dissipate in the limit $\omega\to0$. Projecting this component onto the wall normal gives a factor $(k/q)^2$ at each of the two force vertices, and integrating over $p$ gives
\begin{equation}
 \Sigma_D(k)=\int_{-\infty}^\infty\frac{\dd{p}}{\pi}\left(\frac kq\right)^4\Sr(q),
 \label{eq:image}
\end{equation}
where $\Sr(q)$, the zero-frequency stress spectrum of the homogeneous fluid, is defined from the correlator of $T_{\perp\perp}$ in the same way as $\Sigma_D$ from that of $D$. In the hydrodynamic limit, $\Sr=4\eta$, which recovers Eq.~\eqref{eq:visc} and fixes the normalization of the nonlocal viscosity $\Sr(q)/4$. At finite $q$, $\Sr$ measures dissipation of the transverse normal stress in the sector that contains sound, and its relation to the viscosity that governs transverse shear flow is model dependent. App.~\ref{app:map} gives a second derivation of Eq.~\eqref{eq:image}, from a conformal map that straightens the wall.

Every bulk mode excited by a sinusoidal wall has $q\geq|k|$, and since $p^2=q^2-k^2$, Eq.~\eqref{eq:image} is an Abel transform that may be inverted (App.~\ref{app:inverse}),
\begin{equation}
 \Sr(q)=-q^4\int_q^\infty\frac{\dd{k}}{\sqrt{k^2-q^2}}\,\dv{k}\left[\frac{\Sigma_D(k)}{k^4}\right].
 \label{eq:inverse}
\end{equation}
The drag on ripples at a mirror edge and the nonlocal viscosity of the homogeneous fluid therefore contain the same information. A weak ripple of known height and pitch added to a straight mirror measures $\Sigma_D(k)=2\Gamma_k/(a^2k^2)$ at one wave number, so a set of patterned edges measures the spectrum. At neutrality, where the drag on a sinusoid relative to its viscous value depends only on $k/T$, cooling a single ripple samples the same curve as varying its wave number at fixed temperature.

A reflecting edge of a generic interacting theory need not be a mirror. Bound states along the edge, or fields localized on it, change the force correlator without changing whether the straight edge conserves tangential momentum, and Eq.~\eqref{eq:drag} then still holds while Eq.~\eqref{eq:image} does not. A specular edge of free Dirac fermions is a mirror (App.~\ref{app:dirac-mirror}), and so is the holographic edge of Sec.~\ref{sec:brane}, at leading order in large $N$.

\section{Holographic model}
\label{sec:model}

To evaluate Eqs.~\eqref{eq:drag} and \eqref{eq:image} in a fluid without quasiparticles and test them in channels with explicit nonuniform textures, we need a theory that describes the fluid and its edges together. We use a holographic model in which a black brane describes the thermal state, the sample edges extend into the spacetime, and steady transport follows from the geometry of the horizon. Readers familiar with holographic transport may wish to skip to Sec.~\ref{sec:brane}.

\subsection{Holography in brief}\label{sec:holography}

Holographic duality relates certain strongly interacting quantum field theories, in the limit of a large number $N$ of degrees of freedom per site, to classical gravity in a spacetime with one more dimension~\cite{Maldacena1998,GubserKlebanovPolyakov1998,Witten1998}. For an electron fluid in a sheet, the four-dimensional dual spacetime has a radial coordinate $z$ that runs from the sample at $z=0$ into the bulk. Since larger values of $z$ correspond to longer length scales in the field theory, the radial direction organizes the physics of the fluid by scale~\cite{Hartnoll2009,Zaanen2015,HartnollLucasSachdev2018}.

Each operator of the field theory corresponds to a field in the bulk. The value of the bulk field at $z=0$ acts as the source, while its falloff near the boundary gives the expectation value once the bulk equations have been solved with suitable conditions in the interior. The fields that we need are the bulk metric $g_{MN}$ and a gauge field $A_M$. Their boundary values are the metric of the space on which the sample lives, which couples to the stress tensor $T^{\mu\nu}$, and the electromagnetic potential, which couples to the electric current $J^\mu$. In particular, the boundary value of $A_t$ is the chemical potential $\mu$. The response to a spatial deformation, such as the ripple of Sec.~\ref{sec:wall} after a change of coordinates that straightens the wall (App.~\ref{app:map}), therefore follows by changing the boundary value of the bulk metric.

A thermal state at temperature $T$ is described by a spacetime containing a black brane, a black hole whose horizon extends along the sample at a fixed depth $z=z_h$, of order the thermal length. The fluid temperature is the Hawking temperature of the horizon, while its entropy density is the horizon area per unit area of the sample, divided by $4G$, with $G$ the bulk Newton constant. Perturbations of the bulk fields eventually fall into the horizon, so excitations of the fluid decay at a rate of order $T$, and there are no long-lived quasiparticles. Since fluctuations of the bulk fields are suppressed at large $N$, the classical equations of motion give the leading behaviour of correlation functions at all wavelengths. The same equations thus describe both hydrodynamics on long scales and the response below the thermal length, with no further assumption.

\subsection{Bulk theory and the black brane}\label{sec:gravity}

We consider a strongly interacting quantum field theory in two spatial dimensions with a classical gravitational dual in a four-dimensional, asymptotically anti-de Sitter (AdS) spacetime~\cite{Hartnoll2009,HartnollLucasSachdev2018}. With bulk coordinates $X^M=(t,x,y,z)$, we take the bulk action
\begin{equation}
 S_{\mathrm{bulk}}=\int\dd[4]{X}\sqrt{-g}
 \left(\frac{\mathcal R+6/L^2}{2\kappa^2}
 -\frac{F_{MN}F^{MN}}{4g_F^2}\right),
 \label{eq:bulk-action}
\end{equation}
where $g$ is the determinant of the bulk metric, $\mathcal R$ its Ricci scalar, and $F=\ud A$ the field strength of the gauge field. The AdS radius $L$ sets the cosmological constant, and the couplings $\kappa^2=8\pi G$ and $g_F^2$ fix the normalizations of the stress tensor and of the electric current, both of which scale with the number of degrees of freedom. Eq.~\eqref{eq:bulk-action} describes a conformal fluid with a conserved charge and no further structure, the simplest charged quantum critical fluid with a holographic dual.

In the absence of walls, the equilibrium at temperature $T$ and chemical potential $\mu$ is described by the planar charged black brane, with metric
\begin{equation}
 \ud s^2=\frac{L^2}{z^2}\left[-f(z)\,\ud t^2+\ud x^2+\ud y^2+\frac{\ud z^2}{f(z)}\right],
 \label{eq:planar}
\end{equation}
and gauge potential
\begin{equation}
 A=\mu\left(1-\frac{z}{z_h}\right)\ud t.
\end{equation}
Here, $f(z)$ is the so-called `blackening factor'~\cite{Hartnoll2009}.  Defining $Q^2=\kappa^2\mu^2z_h^2/(2g_F^2L^2)$, it is given by
\begin{equation}
 f(z)=1-(1+Q^2)\frac{z^3}{z_h^3}+Q^2\frac{z^4}{z_h^4},
 \label{eq:blackening}
\end{equation}
which satisfies $f(z=0)=1$ at the boundary and $f(z=z_h)=0$ at the horizon, where the gauge potential also vanishes, as regularity of the Euclidean solution requires. The Hawking temperature follows from the slope of $f$ at the horizon, $f'(z_h)=-4\pi T$, which gives
\begin{equation}
 4\pi Tz_h=3-Q^2.
\end{equation}
At neutrality, $z_h=3/(4\pi T)$, so the horizon lies a fraction of a thermal length from the boundary. Increasing $\mu/T$ from zero to infinity takes $Q^2$ from zero to three.

The thermodynamics of the fluid follows from the area of the horizon and from the electric flux through it. The entropy, charge, and pressure densities are
\begin{equation}
 s=\frac{2\pi L^2}{\kappa^2z_h^2},\qquad
 \rho=\frac{\mu}{g_F^2z_h},\qquad
 P=\frac{L^2(1+Q^2)}{2\kappa^2z_h^3},
 \label{eq:thermo}
\end{equation}
and since the theory is conformal, the energy density is $\epsilon=2P$, so that the enthalpy density is $w=\epsilon+P=sT+\mu\rho$. The shear viscosity is $\eta=s/(4\pi)$~\cite{PolicastroSonStarinets2001,KovtunSonStarinets2005}. At neutrality, every quantity is a power of $T$ times a number, with $s$, $\eta\propto T^2$, and $w\propto T^3$, as scale invariance requires.

\subsection{Steady transport from the horizon}\label{sec:horizon}

Suppose now that we apply a small voltage or temperature difference along a channel. Linear response then requires us to solve the bulk equations linearized about the equilibrium, with sources at $z=0$ and ingoing conditions at the horizon. For steady currents, this problem simplifies considerably~\cite{IqbalLiu2009,Donos2015,BanksDonosGauntlett2015}. With insulating walls, the bulk Maxwell equations conserve the total electric current through a cross-section of the channel as a function of depth $z$, even though its profile changes between the boundary and the horizon. The total heat current is likewise conserved in a stationary state, so both terminal currents can be evaluated on the horizon. There, regularity reduces the linearized constraint equations to the Stokes equations for a charged, incompressible fluid on the spatial section $H$ of the horizon, whose metric is the induced metric of the horizon in the deformed equilibrium.

This horizon fluid has a velocity $v^i$, an electric current $j_H^i$, a charge density $\rho_H$, a viscosity $\eta_0=1/(2\kappa^2)$, and an entropy density $4\pi\eta_0$, all per unit proper area of the horizon. Its velocity convects a charge current $\rho_Hv^i$ and a heat current $4\pi T\eta_0v^i$, so we call this motion the drift. The rest of the electric current, $J^i=j_H^i-\rho_Hv^i$, is the incoherent current. With $\nabla_i v^i=0$ and $\nabla_i j_H^i=0$, both $v^i$ and $j_H^i$ tangent to the insulating walls, and their fluxes through the channel prescribed, the horizon flow minimizes the dissipated power
\begin{equation}
 \mathcal P=\int_H \dd{A}\left[2\eta_0 e_{ij}e^{ij}
 +g_F^2J^iJ_i\right],
 \label{eq:device-power}
\end{equation}
where $\dd{A}$ is the proper area element, $e_{ij}=\nabla_{(i}v_{j)}$ is the strain rate of the drift, and indices are raised with the horizon metric. When $\rho_H$ varies, the incoherent current obeys $\nabla_iJ^i=-v^i\partial_i\rho_H$. The first term is the viscous dissipation of the drift, and the second is Ohmic, with a sheet resistance $g_F^2$. The Euler--Lagrange equations of this minimum are the horizon Stokes equations, in which the horizon pressure and electrochemical potential appear as Lagrange multipliers for incompressibility and charge conservation. Since the minimum $\mathcal P(I,I_Q)$ is quadratic in the charge and heat fluxes, the derivatives of $\mathcal P/2$ with respect to $I$ and $I_Q$ give their conjugate forces, the voltage drop and the temperature drop divided by $T$, respectively, so an isothermal resistance, for example, follows from minimizing $\mathcal P/I^2$ over $I_Q$.

The horizon fluid is not the physical fluid, which lives at $z=0$ and can vary on scales below the thermal length, but it carries the same total fluxes and dissipates the same power. On the flat horizon of the planar black brane, a uniform drift does not dissipate at all, and the incoherent current sees a uniform conductor. Walls deform the horizon, and all of the dissipation that they cause can be read from the deformed horizon geometry. In this sense, the horizon is the floor of Fig.~\ref{fig:schematic}, since a feature of the sample affects steady transport only through what it does to the horizon.

\subsection{Branes as reflecting edges}\label{sec:brane}\label{sec:bcft}

To confine the fluid to a channel, we use the AdS/BCFT construction~\cite{KarchRandall2001,Takayanagi2011,FujitaTakayanagiTonni2011}, in which a field theory on a region $\mathcal M$ with boundary $\partial\mathcal M$ is dual to a bulk region bounded both by $\mathcal M$, at $z=0$, and by an end-of-the-world brane $\mathcal Q$ anchored on $\partial\mathcal M$. For our channel, $\partial\mathcal M$ consists of the two edges of the sample, whose shape we prescribe, and the two components of $\mathcal Q$ continue these edges into the bulk (Fig.~\ref{fig:schematic}). The position of the brane in the bulk is not prescribed. The full action is
\begin{equation}
 S=S_{\rm bulk}+\frac1{\kappa^2}\int_{\mathcal Q}\ud^3\sigma\,\sqrt{-h}\,K+S_{\mathcal Q},
\end{equation}
where $h_{ab}$ is the induced metric on $\mathcal Q$, $K_{ab}=\tfrac12\mathcal L_nh_{ab}$ its extrinsic curvature with $n$ the outward unit normal, the second term is the Gibbons--Hawking--York term~\cite{GibbonsHawking1977,York1972}, and $S_{\mathcal Q}$ is the action of any matter localized on the brane. Because $h_{ab}$ is allowed to vary on $\mathcal Q$, rather than being held fixed as at an ordinary boundary, the variation of the action gives a junction condition that determines where the brane sits~\cite{Takayanagi2011,FujitaTakayanagiTonni2011},
\begin{equation}
 K_{ab}-Kh_{ab}=\kappa^2 T^{\mathcal Q}_{ab},
 \label{eq:brane-junction}
\end{equation}
where $T^{\mathcal Q}_{ab}$ is the stress tensor of the matter on the brane. For the gauge field, we require $n_MF^{Ma}=0$ on $\mathcal Q$, which makes the walls electrically insulating.

Eq.~\eqref{eq:brane-junction} is the general form of the boundary condition, and different choices of the matter on the brane give different edges. For instance, constant tension contributes a term proportional to $h_{ab}$, so that $K_{ab}\propto h_{ab}$ and the brane bends toward or away from the fluid as it descends toward the horizon. Fields localized on the brane contribute their own stress, and a field whose source varies along the edge can absorb momentum even at a straight wall. We use such a field as a check in Sec.~\ref{sec:discussion} and App.~\ref{app:axion}.

In this paper, we take a brane without tension or other matter, for which Eq.~\eqref{eq:brane-junction} reduces to $K_{ab}=0$. Together with $n_MF^{Ma}=0$, these are exactly the conditions satisfied at a plane of reflection symmetry, since the metric components along such a plane are even under the reflection while the normal Maxwell flux is odd. The equilibrium of a straight strip is therefore a slice of the planar black brane, in which the fluid is homogeneous all the way to each edge. Three consequences follow, and they are what make this brane a reflecting edge in the sense of Sec.~\ref{sec:wall}. First, a straight wall allows perfect slip, since neither heat nor charge crosses the brane on the horizon and the tangential viscous traction vanishes there, so friction can arise only from the shape of the wall. Second, linear response about a straight wall follows from that of the full plane by the method of images, so the edge is a mirror and Eq.~\eqref{eq:image} applies, as was found for the stress tensor in vacuum~\cite{Miao2019}. Third, in conformal coordinates that straighten a textured wall, the brane conditions remain local and linear (App.~\ref{app:map}), so the response to weak texture can be computed on the planar black brane. In these respects, the tensionless brane plays the role of a specular wall in kinetic theory. A straight strip also admits a horizonless solution~\cite{HorowitzMyers1998}, which has the lower free energy only for widths below about half a thermal length (App.~\ref{app:saddle}), well below the widths that we consider.

\subsection{Stress spectrum}\label{sec:spectra}

We have seen that the drag on a mirror requires the stress spectrum $\Sr(q)$ of the homogeneous fluid. To compute it, we apply a static metric source $\delta g_{yy}$ with wave vector along $x$ to the black brane and numerically solve the linearized Einstein equations for the fractional modulation $\tau(q)$ that it produces in the horizon metric, per unit modulation at the boundary (App.~\ref{app:brane}). At nonzero density, the same source also modulates the horizon charge density, by a fraction $c(q)$.

To relate these modulations to $\Sr$, let the source $\delta g_{\perp\perp}=2\Omega\cos\mathbf q\cdot\mathbf x$ move at a small velocity $V$ along $\mathbf q$. Through its coupling to $T_{\perp\perp}$, it does work at the rate $q^2V^2\Omega^2\Sr(q)/2$ per unit area. In the frame of the source, the horizon fluid flows past a modulated horizon, and incompressibility requires a fractional change $-\tau\Omega\cos\mathbf q\cdot\mathbf x$ in its velocity, whose strain dissipates $2\eta\,q^2V^2\tau^2\Omega^2$ per unit area. At nonzero density, charge conservation also requires an incoherent current $-\rho Vc\,\Omega\cos\mathbf q\cdot\mathbf x$, which dissipates a further $g_F^2\rho^2V^2c^2\Omega^2/2$. Equating the work to the total dissipation gives
\begin{equation}
 \Sr(q)=4\eta\,\tau(q)^2+\frac{g_F^2\rho^2c(q)^2}{q^2},
 \label{eq:spectrum}
\end{equation}
and only the first term survives at neutrality. A direct calculation of the boundary stress agrees with Eq.~\eqref{eq:spectrum} within the numerical accuracy described in App.~\ref{app:brane}.

\begin{figure}[t]
\centering\includegraphics[width=\columnwidth]{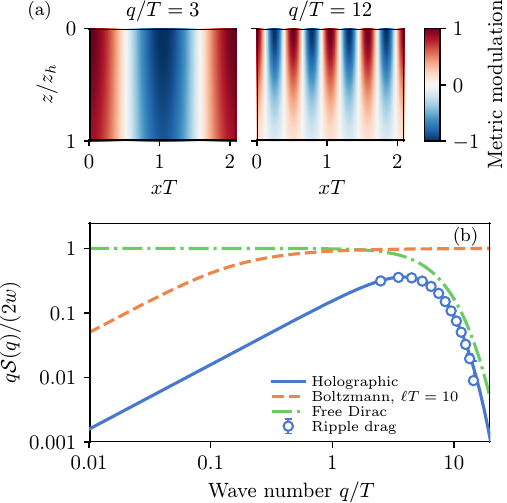}
\caption{Response of the clean fluid at charge neutrality. (a) Transverse spatial metric modulation of the black brane, normalized to its peak at the boundary $z=0$, for coarse and fine ripples of wave number $q$. The fine ripple decays before reaching the horizon at $z=z_h$. (b) Zero-frequency stress spectrum in units of $2w/q$ for the holographic fluid, the conserving Boltzmann model with $\ell_{\mathrm{mfp}}T=10$, and collisionless Dirac carriers (Sec.~\ref{sec:kinetic}). The Boltzmann model is controlled at $q\ll T$ and shown at larger $q$ for comparison. Circles show a reconstruction of the holographic spectrum via Eq.~\eqref{eq:inverse} from measured drags in Einstein-Maxwell simulations at $k/T=2,\ldots,15$, while bars bound the unmeasured tail (App.~\ref{app:finite-inverse}).}
\label{fig:response}
\end{figure}

Eq.~\eqref{eq:spectrum} makes the picture of the introduction precise. In the holographic fluid, a ripple absorbs momentum only to the extent that the metric perturbation it sources reaches the horizon, where dissipation occurs. At $q\ll T$, the perturbation reaches the horizon unchanged, $\tau\to1$, and $\Sr\to4\eta$. At $q\gg T$, it decays as it propagates into the bulk (Fig.~\ref{fig:response}(a)). A WKB solution of the radial equation gives its attenuation at neutrality (App.~\ref{app:brane}),
\begin{equation}
 \tau(q)\propto(q/T)^{3/2}e^{-\alpha q/2T},
\end{equation}
where the exponent $\alpha$ is twice the radial optical distance from the boundary to the horizon, in units of $1/T$, and is given by
\begin{equation}
 \alpha=2Tz_h\int_0^1\frac{\dd{u}}{\sqrt{1-u^3}}\simeq0.67.
 \label{eq:alpha}
\end{equation}
The spectrum therefore decays as $\Sr\propto q^3e^{-\alpha q/T}$. The same integral also sets the decay of the nonlocal conductivity of this fluid~\cite{Banerjee2020,HuangLucas2022}. Fig.~\ref{fig:response}(b) shows that the departure from the viscous value is gradual. At neutrality, the spectrum falls to half its viscous value only near $q=4.5T$.

To test the response predicted for weakly corrugated walls, we also solve the full nonlinear Einstein--Maxwell equations in periodic channels with prescribed wall shapes~\cite{HolograpyCode}. We extract the drag and the lost electrical width from the horizon flow, with the numerical methods and validation checks given in App.~\ref{app:numerics}.

\section{With and without quasiparticles}
\label{sec:kinetic}

With $\Sr(q)$ for the holographic fluid in hand, we can compare it with the spectrum of a Dirac fluid of quasiparticles at neutrality and ask whether and how the resulting drags differ.

\subsection{Kinetic Dirac fluid}\label{sec:dirac-model}

Throughout the rest of this paper, we often compare our holographic results with those of a kinetic Dirac fluid, so we should establish what we mean by the latter. We describe the Dirac fluid by a Boltzmann equation with a mean free path $\ell_{\mathrm{mfp}}$ and a collision integral that conserves energy and momentum. A specular edge acts as a mirror for this fluid as well, so Eq.~\eqref{eq:image} still applies. In the steady state, the linearized Boltzmann equation gives the stress spectrum~\cite{Bajec2024} (App.~\ref{app:kinetic}),
\begin{equation}
 \Sr_{\rm kin}(q)=\frac{2w\ell_{\mathrm{mfp}}}{1+\sqrt{1+q^2\ell_{\mathrm{mfp}}^2}},
 \label{eq:kinetic}
\end{equation}
where $w$ is the enthalpy density. This spectrum interpolates between the viscous value $w\ell_{\mathrm{mfp}}=4\eta$ at $q\ell_{\mathrm{mfp}}\ll1$ and the ballistic value $2w/q$ at $q\ell_{\mathrm{mfp}}\gg1$. It also follows from the nonlocal conductivity of the same model~\cite{NazaryanLevitov2024}.

At weak Coulomb coupling $\alpha_{\rm C}\ll1$, the carrier mean free path scales as $\ell_{\mathrm{mfp}}\sim\ell_T/\alpha_{\rm C}^2$ up to logarithmic corrections~\cite{Fritz2008,MullerSchmalianFritz2009}. In graphene near neutrality, the collision rate inferred from terahertz conductivity is of order the Planckian rate $k_{\rm B}T/\hbar$~\cite{Gallagher2019,HartnollMackenzie2022}, which leaves little separation between the thermal and collision scales.

For $\ell_{\mathrm{mfp}}T\gg1$, Eq.~\eqref{eq:kinetic} describes the collisional-to-ballistic crossover at $q\ll T$, including a ballistic window $1/\ell_{\mathrm{mfp}}\ll q\ll T$. At $q\sim T$, the quantum mechanics of scattering matters: elastic transfer of momentum $q$ requires a carrier momentum of at least $q/2$. The exact collisionless Dirac spectrum captures this thermal crossover and the $e^{-q/2T}$ tail (App.~\ref{app:kinetic}). Fig.~\ref{fig:response} shows the Boltzmann and free spectra separately, alongside the holographic spectrum.

Both fluids recover the Stokes result for sufficiently coarse texture, that is, compared to $1/T$ in the holographic fluid and with both $\ell_{\mathrm{mfp}}$ and $1/T$ in the weakly coupled Dirac fluid. The drag in this limit is set by each fluid's viscosity. For a long Dirac mean free path, the Boltzmann and free spectra both tend to $2w/q$ in the ballistic window $1/\ell_{\mathrm{mfp}}\ll q\ll T$.

\begin{figure}[t]
\centering\includegraphics[width=\columnwidth]{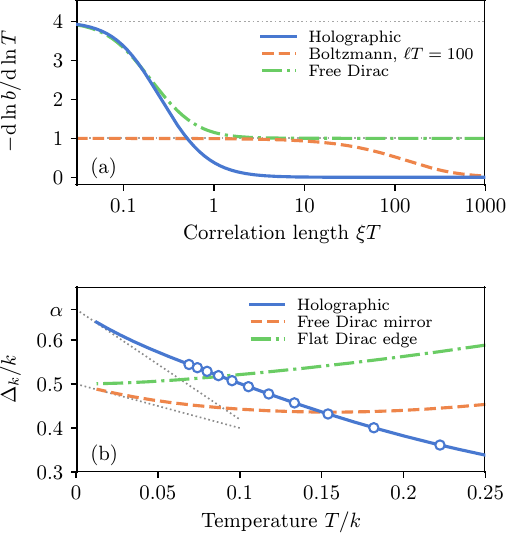}
\caption{Edge drag at charge neutrality. (a) Effective temperature exponent of the slip length for a fixed mirror wall with Gaussian roughness of correlation length $\xi$. The Boltzmann curve, at $\ell_{\mathrm{mfp}}T=100$, extends the semiclassical result from coarse texture ($\xi T\gg1$) to fine texture, while the collisionless free Dirac result applies to a weakly coupled fluid for $\xi\ll\ell_{\mathrm{mfp}}$. (b) Slip-length activation energy for a single ripple of wave number $k$, plotted against temperature with low-temperature limits on the vertical axis. Circles show slopes between adjacent temperatures in the Einstein-Maxwell simulations. Dotted lines give the expansions of Eq.~\eqref{eq:rates}, and the dot-dashed line gives the free Dirac result for an edge with a flat bound band. For the free Dirac curves, we define $b=\eta_{\rm ref}/\Gamma$ with $\eta_{\rm ref}\propto T^2$, as appropriate to a weakly interacting fluid at fixed coupling.}
\label{fig:freezeout}
\end{figure}

\subsection{Random walls}\label{sec:random}

Fig.~\ref{fig:freezeout}(a) shows how the slip length of a fixed random wall depends on temperature, for Gaussian roughness with $\langle d(x)d(0)\rangle=\drms^2e^{-x^2/2\xi^2}$. For this wall, the geometric slip length of Eq.~\eqref{eq:visc} is $b_{\rm visc}^{-1}=4\sqrt{2/\pi}\,\drms^2/\xi^3$. For the holographic fluid, the effective exponent $-\ud\ln b/\ud\ln T$ rises directly from zero to four on cooling (reading right to left), as the thermal length grows beyond the roughness scale. The crossover occurs when the roughness scale is near the thermal length, and Eq.~\eqref{eq:drag} gives about half of the viscous drag at $\xi=1/(2T)$ (App.~\ref{app:random}). In graphene at $100$~K, an edge whose roughness is correlated over $40$~nm would therefore slip about twice as far as a Stokes calculation predicts.

In the short-range limit, the slip length follows Eq.~\eqref{eq:short} with a prefactor that depends on the fluid. At equal enthalpy, the drag on fine roughness is about twice as large for collisionless Dirac carriers at a mirror as in the holographic fluid (Apps.~\ref{app:brane} and~\ref{app:edges}).

On the other hand, a weakly coupled fluid differs qualitatively, since ballistic motion reduces its stress fluctuations. A texture with $1/T\ll\xi\ll\ell_{\mathrm{mfp}}$ feels the friction of classical particles that reflect specularly from tilted facets, with
\begin{equation}
 b=\frac{3\pi}{32}\,\frac{\ell_{\mathrm{mfp}}}{\langle(\partial_xd)^2\rangle}
 \label{eq:ballistic-slip}
\end{equation}
(App.~\ref{app:ballistic}). At a fixed dimensionless coupling, $\ell_{\mathrm{mfp}}\propto1/T$ up to logarithms~\cite{Fritz2008,MullerSchmalianFritz2009}, so the exponent pauses near unity before rising to four. A broad plateau requires a mean free path much longer than the thermal length, however, and for $\ell_{\mathrm{mfp}}T$ of only a few, as estimated for graphene~\cite{Kotov2012,Kiselev2019}, it closes. The holographic fluid, which has no window between the thermal length and a mean free path, passes directly from geometric slip to the $T^{-4}$ law.

\subsection{Freeze-out of a fine ripple}
\label{sec:freezeout}
\label{sec:activation}
\label{sec:freezeout-resolved}

The random walls studied above average the force spectrum over many wave numbers. If a clean wall is patterned with a single sinusoid, however, the momentum transferred along the edge is fixed. As a neutral fluid cools, $k/T$ changes, and its drag follows the spectrum into its tail.

For a ripple $a\cos kx$, we write the drag in units of its Stokes value as
\begin{equation}
 A(k/T)=\frac{\Gamma_k}{\eta a^2k^3}=\frac{b_{\rm visc}}{b_k}.
\end{equation}
We wish to compare the response in the holographic fluid with that of a kinetic Dirac fluid and free Dirac carriers. For free Dirac carriers, which have no finite collision-limited viscosity, we must use a scale-invariant reference $\eta_{\rm ref}\propto T^2$ in this normalization. Its constant coefficient does not affect the activation slope. As we cool at fixed $k$ and $a$, the geometric slip length $b_{\rm visc}$ remains fixed, and the patterned sinusoid passes through the cutoff of $\Sr$. The logarithmic slope
\begin{equation}
 \frac{\Delta_k}{k}=-\frac{\ud\ln A}{\ud(k/T)}
\end{equation}
then gives the local `activation energy' of the slip length, $b_k\propto e^{\Delta_k/T}$. Since the projection in Eq.~\eqref{eq:image} has finite weight at $p=0$, the drag inherits the exponential decay of $\Sr$, so that at $k\gg T$, the resulting activation energies are (App.~\ref{app:cooling})
\begin{subequations}
 \label{eq:rates}
\begin{align}
 \Delta_k^{\rm holo}&=\alpha k-\tfrac52T,\\
 \Delta_k^{\rm free}&=\tfrac12k-T.
\end{align}
\end{subequations}
For the collisionless Dirac mirror, $\Delta_k^{\rm free}$ approaches $k/2$ from below with the $T^2$ reference normalization. The holographic activation energy instead rises through $k/2$ near $k=10T$ and continues toward $\alpha k$, as shown in Fig.~\ref{fig:freezeout}(b), by which point the holographic drag has fallen to a few percent of its Stokes value.

For an edge that preserves the relativistic spectrum along its length, thermal analyticity suggests that the spectral weight transferring momentum $k$ at low frequency decays at least as fast as $e^{-k/2T}$~\cite{Bros1994,Banerjee2020}, so that the limiting activation energy is at least $k/2$ (App.~\ref{app:thermal}). At a Dirac mirror, for instance, the wall force couples to elastic transitions arbitrarily close to this threshold, so the drag saturates the bound. The faster asymptotic decay in classical gravity means that the leading large-$N$ wall response has no contribution at that threshold.

To test this crossing directly, we cool a channel with two sinusoidal walls at exactly zero density, holding the width and the ripple height fixed in units of the wavelength, and extract the drag per wall from the interior velocity profile. The activation energies obtained from adjacent temperatures, shown as circles in Fig.~\ref{fig:freezeout}(b), rise through $k/2$ where the clean spectrum predicts, and they agree with that prediction to a few parts in $10^4$. The crossing persists when we halve the ripple height, refine the grid, or widen the channel (App.~\ref{app:freezeout-checks}). When inserted into Eq.~\eqref{eq:inverse}, the same drags reconstruct the clean spectrum to within about a percent (Fig.~\ref{fig:response} and App.~\ref{app:finite-inverse}).

A slope above $k/2$ at a single temperature is not decisive, since at a free Dirac edge with a flat bound band the slope approaches $k/2$ from above on cooling, whereas the holographic slope rises toward $\alpha k$ (App.~\ref{app:edges}).

In graphene, the crossing corresponds to a ripple period of about $80$~nm at $60$~K. A nanometre-scale ripple of this period removes only a small fraction of a percent of the heat current through a micrometre-wide channel, however, and this fraction falls by an order of magnitude on cooling to $40$~K (App.~\ref{app:heat-signal}). The small signal makes the activation slope primarily a theoretical diagnostic. An electrical test described in Sec.~\ref{sec:pitches} is more accessible.

\section{Heat and charge at one edge}
\label{sec:charge}

So far we have considered the drift, which at neutrality carries heat but no charge. A critical fluid also supports an incoherent current~\cite{DavisonGouteraux2015,DavisonGouterauxHartnoll2015} flowing relative to the drift, and at neutrality this current carries all of the charge and no momentum. This component of the current feels no friction from a reflecting wall, but it must still flow around the texture. 
\subsection{Lost width}\label{sec:width}

We define the conducting width of a strip whose mean walls are a distance $W$ apart by the total current $I$ that a tangential field $E_\parallel$ drives at neutrality. For identical, well-separated edges we can write
\begin{equation}
 W_{\rm eff}=\frac{I}{\sigma_{\rm inc}E_\parallel}=W-2\delta_J,
\end{equation}
where $\sigma_{\rm inc}$ is the conductivity of the homogeneous fluid at zero drift and $\delta_J$ is the effective `lost width' at each edge. The drift and the incoherent current thus see the same edge through two different numbers, the slip length and the lost width. 

In the holographic fluid, the incoherent current at zero drift dissipates on the horizon as an Ohmic sheet of uniform conductivity $1/g_F^2$, according to Eq.~\eqref{eq:device-power}. The dissipation of an Ohmic current in two dimensions is invariant under a rescaling of the metric, so in the conformal coordinates that straighten the textured wall (App.~\ref{app:map}), the metric source drops out at leading order. What remains is an inward shift of the wall as seen from the interior of the channel, which an explicit construction of the conformal map produces to second order in the height. Averaged over the texture, this shift gives
\begin{equation}
 \delta_J^{\rm cl}=\int\frac{\dd{k}}{2\pi}\,|k|\,S_d(k),
 \label{eq:width}
\end{equation}
which is nothing but the width that the same texture removes from a classical conductor, independently of the thermal length. For a sinusoid $a\cos kx$, $\delta_J^{\rm cl}=ka^2/2$. For texture much coarser than the thermal length, this result should hold in any neutral critical fluid in two dimensions, whose conductivity does not depend on temperature, as it is an automatic consequence of conformal invariance. For fine texture, however, the approximate agreement is particular to the Einstein--Maxwell theory, because the horizon differs from the sample in its conformal shape only at second order in the height for this theory. The resulting correction adds at most $\delta_J^{\rm cl}/64$, the value reached for a fine sinusoidal ripple (App.~\ref{app:width}).

We note also that the result is compatible with the nonlocal conductivity of the fluid, which is cut off at wave numbers of order $T$~\cite{HuangLucas2022}. Because the total current through a cross-section is the same at every depth, the conductance is fixed at the horizon, where the texture has been smoothed away but the channel has been narrowed. The nonlocal conductivity governs how the current density is distributed near the sample, within about a thermal length of the wall, so that at neutrality, the drift treats fine texture as smooth, whereas the incoherent current responds to texture of any scale. Sec.~\ref{sec:resolved} illustrates how far apart the two responses to a single wall can be.

\begin{figure}[t]
\centering\includegraphics[width=\columnwidth]{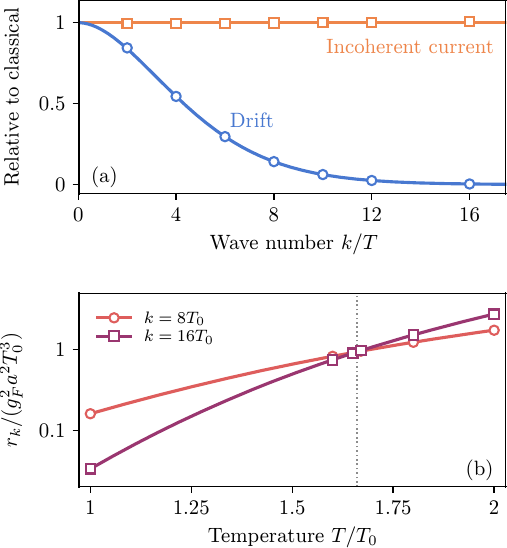}
\caption{Simulated channels with sinusoidal walls at nonzero density (markers) and clean-fluid predictions (curves). (a) At $\mu/T=5$, drift drag relative to its viscous value and incoherent-current obstruction relative to its classical value, marked by the horizontal line. (b) Excess resistance per unit length for two channels at the same fixed charge density, differing only in ripple wave number. The dotted line marks the predicted crossing.}
\label{fig:density}
\end{figure}

\subsection{Two ripples at fixed density}\label{sec:pitches}

At nonzero density, the drift also carries charge, so the drag on the drift enters the electrical resistance. In a straight channel of width $W$ with rippled walls, a current $I$ carried by the drift $U=I/(\rho W)$ requires an electric force that balances the drag on both walls, $\rho WE=2\Gamma_kU$, so the excess resistance per unit length is
\begin{equation}
 r_k=\frac{2\Gamma_k}{\rho^2W^2}.
\end{equation}
This drag is entirely due to the ripple, since a straight channel would support the drift without dissipation. On cooling at fixed density, $\mu/T$ grows, and the chemical potential eventually sets the cutoff of $\Sr(q)$ in place of the temperature (App.~\ref{app:brane}). The slip length of a fixed random wall then grows much more slowly than $T^{-4}$, so this law holds only at neutrality or at fixed $\mu/T$.

The movement of the cutoff gives an additional electrical test of the stress spectrum. Consider two channels whose walls have ripples of equal height but different wave numbers. In the viscous limit, the drag grows as $k^3$, so the finer ripple gives the larger resistance, but as the cutoff moves to lower wave numbers on cooling, the finer ripple loses its drag first, and the resistances can reverse order. For ripples of wave numbers $8T_0$ and $16T_0$, at the density for which the clean fluid has $\mu=5T_0$, the clean spectrum predicts that the two resistances cross near $1.66T_0$. Our simulations agree with the predictions to within a fraction of a percent and reverse order at the predicted temperature, as illustrated in Fig.~\ref{fig:density}(b) and explained in App.~\ref{app:density}. In graphene with $T_0=100$~K, the two periods are about $60$ and $30$~nm, and the reversal lies near $170$~K. Because the reversal can be read directly from two devices that differ only in their walls, it may present a more accessible experimental test than the activation slope at neutrality.

Lastly, the same channels at $\mu/T=5$ also test the lost width away from neutrality; in Fig.~\ref{fig:density}(a), as the pitch shortens, the drag falls well below a percent of its viscous value, whereas the obstruction of the incoherent current stays within a percent of its classical value.

\section{Beyond weak texture}
\label{sec:resolved}

The predictions of the previous sections are second order in the height (and slope) of the wall textures. To move beyond this weak texture limit, we solve the Einstein-Maxwell equations numerically for nearly neutral equilibria with explicit rough textures (App.~\ref{app:numerics}), imposing $K_{ab}=0$ and $n_MF^{Ma}=0$ on each facet, and obtain linear transport from the horizon flow.

\begin{figure}[t]
\centering\includegraphics[width=\columnwidth]{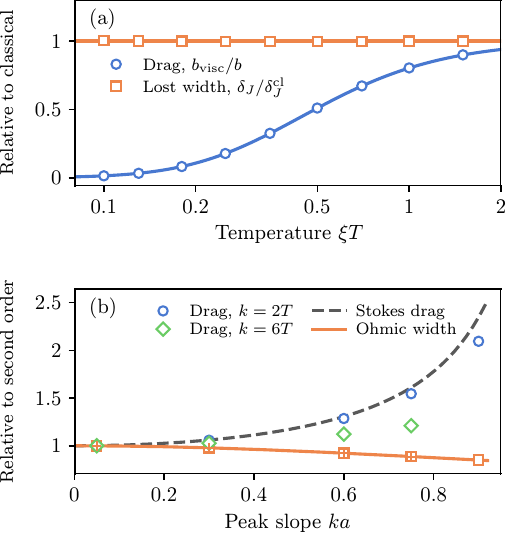}
\caption{Nearly neutral holographic channels with fully resolved walls (markers, $\mu/T=0.01$). (a) Drag and `lost electrical width' as a function of temperature with a fixed random wall. Curves give Eq.~\eqref{eq:drag} and the classical width of Eq.~\eqref{eq:width}, without fitted parameters. (b) Both quantities versus peak slope for a sinusoidal wall $a\cos kx$, normalized by their second-order values. Squares and plus signs mark the lost width at $k=2T$ and $6T$, respectively, while the solid line gives the exact Ohmic result for the same outline, computed numerically. The drag follows the dashed Stokes curve only when $k$ is small compared with the thermal cutoff.}
\label{fig:walls}
\end{figure}

\subsection{Heat and charge again}\label{sec:one-wall}

We first imagine cooling a fluid past a fixed random wall, constructed from spatial Fourier harmonics with random phases and a Gaussian envelope of correlation length $\xi$. As $\xi T$ falls by more than an order of magnitude (App.~\ref{app:random}), the drag falls to about a percent of its viscous value, giving a slip length about seventy times its geometric value. The lost electrical width, by contrast, remains within half a percent of its classical value, as shown in Fig.~\ref{fig:walls}(a). With the finite width of the channel included, Eq.~\eqref{eq:drag} accounts for the measured drag throughout. We thus observe that the same rough edge becomes nearly frictionless for heat on cooling while obstructing charge as much as ever.

\subsection{Steep walls}\label{sec:steep}

A real test of the perturbative calculations is for steep walls with $ka \sim 1$. For sinusoidal walls of increasing slope, at $k=2T$ and $6T$, the lost width agrees with that of a classical Ohmic conductor with the same outline at every slope that we studied, as shown in Fig.~\ref{fig:walls}(b); we note, however, that the Einstein-Maxwell equations become numerically stiff with fine corrugation. Steepening the coarser ripple increases the drag nearly as much as it does in a free-traction Stokes fluid with the same outline~\cite{Richardson1973,KamrinBazantStone2010}, whereas at $k=6T$ the enhancement beyond second order is only about a third of the Stokes enhancement (App.~\ref{app:steep}). The correction to the drag beyond second order in the height therefore depends on how the fluid responds below the thermal length, whereas the lost width remains close to the classical geometric result.

\section{Discussion}
\label{sec:discussion}

We have studied strongly correlated, scale invariant fluids in the presence of reflective edges, finding that the drag on a reflecting edge patterned with ripples of known shape measures fluctuations of the normal force on a straight edge. If the edge is a mirror, those fluctuations follow from the stress in the bulk, so measurements at several pitches can be inverted to recover its spectrum. We computed this spectrum for a holographic fluid without quasiparticles, compared it with that of a kinetic Dirac fluid, and tested the resulting drag in channels with fully resolved walls. Both fluids recover Stokes flow on ripples coarse compared with their respective characteristic lengths, with drag set by each fluid's viscosity. On fine ripples, however, the low-temperature slope probes the spectral weight coupled to the wall force. It distinguishes the fluids because the limiting activation energy of the holographic drag exceeds the $k/2$ threshold for free Dirac carriers at a mirror. Meanwhile, the electrical width lost to the same texture stays close to the classical result.

Certainly, much of this structure does not depend on holography. The drag formula~\eqref{eq:drag} holds for any edge whose straight form conserves tangential momentum, the image relation and its inversion hold for any mirror, including a specular edge of free Dirac fermions, and both limits of the slip length follow from hydrodynamics and scale invariance. What is specific to the holographic fluid is the shape of the spectrum below the thermal length, and in particular the rate $\alpha$ at which a fine ripple decouples, together with the nearly classical lost width, which reflects the uniform conductivity of the Einstein--Maxwell horizon. It is unsurprising that the holographic fluid agrees well with the kinetic Dirac fluid at long wavelengths, since both admit the same hydrodynamic description. We nevertheless find it striking that, despite their very different microscopic descriptions, the holographic fluid and free Dirac fermions behave qualitatively similarly, in that both exhibit exponentially suppressed drag on fine ripples.

The strongest assumption about the edge is that it is a mirror with no internal degrees of freedom. A brane with tension, or fields localized on it, would change the force correlator, just as slow edge states do for quasiparticles, and the image inversion would no longer apply. Eq.~\eqref{eq:drag}, however, would still hold if the straight edge conserved tangential momentum. We can also allow the straight wall to absorb momentum by anchoring a massless scalar on the brane with a source that varies linearly along the edge. After we subtract the resulting background drag, the activation energy of the ripple drag still rises through $k/2$ (App.~\ref{app:axion}). In a kinetic picture, an etched edge that scatters carriers diffusely on the atomic scale would have a slip length of order the mean free path, with the texture studied here contributing a correction to that friction. Still, the reflecting edges studied here provide a reference for smooth edges and for edges patterned on purpose, as well as a starting point from which other edges can be built by adding matter to the brane.

Worth noting also is that the holographic results describe a single theory at leading order in large $N$. If corrections suppressed by $1/N^2$ restore the Dirac threshold, large $N$ gives a parametrically wide window above it, but not an asymptotic one (App.~\ref{sec:finite-n}). The model also has no Fermi surface or long-range Coulomb interaction. The $T^{-4}$ law holds at neutrality or at fixed $\mu/T$, whereas in a fluid cooled at fixed density the chemical potential eventually sets the cutoff in place of the temperature.

Perhaps the most accessible test is the reversal in the resistances of two rippled channels on cooling at fixed density, which requires only electrical measurements on devices that differ in their walls. With several pitches, such channels would measure the force response at each wave number, while at neutrality their heat and charge conductances would separately measure the drag and the lost width. The same numerical solver~\cite{HolograpyCode} employed in this paper also makes it possible to repeat the construction with other matter on the brane and in other bulk theories, and so explore how the response changes when the edge is no longer a mirror. We leave these generalizations to future work.

\begin{acknowledgments}I would like to thank Johannes Geurs, Thomas Scaffidi, Evan Wickenden, and especially Andrew Lucas for valuable feedback on the manuscript. This work utilized the Alpine high performance computing resource at the University of Colorado Boulder. Alpine is jointly funded by the University of Colorado Boulder, the University of Colorado Anschutz, Colorado State University, and the National Science Foundation (award 2201538). OpenAI's Codex assisted with numerical methods, figure generation, and copyediting.
\end{acknowledgments}

\section*{Data and code availability}
Our open-source Einstein--Maxwell solver is available online~\cite{HolograpyCode}, and the Python scripts used to generate the data and produce the figures are available in a separate repository~\cite{PatternedEdgesCode}.

\appendix
\renewcommand{\thesubsection}{\thesection.\arabic{subsection}}
\renewcommand{\thesubsubsection}{\thesubsection.\arabic{subsubsection}}

\section{Straightening the wall}
\label{app:map}

\subsection{Conformal map}

To express the response to a rough wall in terms of the planar stress correlator, we choose coordinates in which the wall is straight. Let $Z=X+iY$ label the half-plane with $Y>0$ inside the fluid. To first order in the height, the conformal map $Z\to Z+\zeta(Z)$ takes this half-plane to the physical region if $\mathrm{Im}\,\zeta=-d$ at $Y=0$. In the half-plane coordinates, the boundary metric is $-\dd{t}^2+e^{2\Omega}|\dd{Z}|^2$, where the wall profile enters through the spatial Weyl factor $\Omega=\mathrm{Re}\,\zeta'$, given by
\begin{equation}
 \Omega=\int\frac{\dd{k}}{2\pi}\,|k|\,d_k\,e^{ikX-|kY|},
 \label{eq:weyl}
\end{equation}
which acts as a source for the stress tensor. Because the map preserves angles, lines of constant $X$ still meet the brane normally. In these coordinates, the straight brane obeys $\partial_Yg_{ab}=0$ and $F_{Ya}=0$, so we can reflect the solution across $Y=0$ and calculate the response on the planar black brane, with the source in Eq.~\eqref{eq:weyl} extended to both signs of $Y$.

This formulation also gives a second derivation of Eq.~\eqref{eq:image}. For a ripple $d=a\cos kX$ with $k>0$, the Fourier amplitude of Eq.~\eqref{eq:weyl} at transverse wave number $p$ is $2k^2a/q^2$, where $q^2=k^2+p^2$. At each wave vector $\mathbf q$, a change of coordinates brings the source to the purely transverse form $\delta g_{\perp\perp}=2\Omega$, so it couples to the stress component $T_{\perp\perp}$. In the rest frame of the drift, the source oscillates at $\omega=kU$. Since the physical fluid occupies one half of the reflected plane, its share of the dissipated power is
\begin{equation}
 \Gamma_kU^2=\frac12\cdot\frac{(kU)^2}{2}\int\frac{\dd{p}}{2\pi}\left(\frac{2k^2a}{q^2}\right)^2\Sr(q),
\end{equation}
in agreement with Eqs.~\eqref{eq:drag} and \eqref{eq:image} for a sinusoid.

For a sinusoidal wall of weak amplitude, the conformal map that takes the line $Y=0$ to the curve $Y=-a\cos kX$, up to terms of order $a^3$, is
\begin{equation}
 Z\to Z+\frac i2ka^2-iae^{ikZ}-\frac i2ka^2e^{2ikZ}.
 \label{eq:second}
\end{equation}
Far from the wall, only the displacement $ka^2/2$ into the fluid survives, so the current in the interior flows as if the conductor ended at a straight wall shifted inward by this distance. Averaging over a random spectrum of heights gives the classical width lost per wall,
\begin{equation}
 \delta_J^{\rm cl}=\int\frac{\dd{k}}{2\pi}\,|k| S_d(k).
 \label{eq:width-map}
\end{equation}

\subsection{Force correlator of a strip}\label{app:strip}

To compare the single mirror edge of Sec.~\ref{sec:mirror} with our simulations, we need the force on each wall of a strip of width $W$. At leading order in $1/N$, summing the mirror images of the planar stress correlator gives the correlator of the clean strip, in which the allowed transverse wave numbers are $n\pi/W$. The force correlator on one wall is then $\sum_{n\geq0}(2-\delta_{n0})\,G^R_{yy,yy}(\omega,k,n\pi/W)/W$, which recovers the integral $\int\dd{p}/\pi$ in Eq.~\eqref{eq:image} as $W\to\infty$. In the correlator between opposite walls, each mode acquires a factor of $(-1)^n$. When the two walls have equal outward displacements, the two correlators add, so odd modes cancel, and the even modes enter with twice their original weight. The friction (per wall) for a ripple $a\cos kx$ is then
\begin{equation}
 \Gamma_k=\frac{a^2k^2}{W}\sum_{n=0,2,\ldots}(2-\delta_{n0})\left(\frac k{q_n}\right)^4\Sr(q_n),
 \label{eq:strip}
\end{equation}
with $q_n^2=k^2+(n\pi/W)^2$. At nonzero density $\rho$, a current $I$ carried by the drift requires a velocity $U=I/(\rho W)$. Balancing the electric force against the drag on both walls gives $\rho WE=2\Gamma_kU$, so the excess resistance per unit length is $r_k=2\Gamma_k/(\rho^2W^2)$. This resistance is entirely due to the ripple, since a straight channel would support the drift without any dissipation.

\subsection{Inversion of the projection}\label{app:inverse}

To recover the bulk stress spectrum from the force on a single mirror edge, we write $F(k)=\Sigma_D(k)/k^4$ and change variables to $u=k^2$ and $v=q^2$. With $g(v)=\Sr(\sqrt v)/v^2$, Eq.~\eqref{eq:image} takes the form of an Abel transform~\cite{Bracewell2000}, $F(\sqrt u)=\pi^{-1}\int_u^\infty\dd{v}\,g(v)/\sqrt{v-u}$. Applying the same kernel a second time gives
\begin{equation}
 \int_w^\infty\dd{u}\,\frac{F(\sqrt u)}{\sqrt{u-w}}=\int_w^\infty\dd{v}\,g(v),
\end{equation}
since $\int_w^v\dd{u}\,[(v-u)(u-w)]^{-1/2}=\pi$. Shifting $u=w+t$ before differentiating with respect to $w$ gives Eq.~\eqref{eq:inverse}, provided $\Sr$ is differentiable for $q>0$ and both $\Sr$ and $q\Sr'$ are bounded at large $q$. For example, the constant viscous spectrum gives $F=2\eta/k^3$, from which the inverse recovers $4\eta$.

\subsection{Inverting a finite set of ripple drags}\label{app:finite-inverse}

At neutrality, cooling a ripple at fixed $ka$ and $kW$ gives the normalized drag $A(x)=\Gamma_k/(\eta a^2k^3)$ as a function of $x=k/T$. The Einstein--Maxwell simulations give $A$ at integer $x$ from $2$ to $X=15$. We use these values to reconstruct the spectrum and estimate the contribution from the unmeasured tail.

To reconstruct the spectrum at $y=q/T$, we interpolate $\ln A$ linearly between adjacent points, so that the derivative on each interval is the logarithmic slope measured there. Since $\Sigma_D(k)=2\eta k A(x)$ for a weak sinusoid, the contribution of this measured range to the inverse in Eq.~\eqref{eq:inverse} is
\begin{equation}
 R_X(y)=-\frac{y^4}{2}\int_y^X\frac{\dd{x}}{\sqrt{x^2-y^2}}\,\dv{}{x}\left[\frac{A(x)}{x^3}\right].
 \label{eq:finiteinverse}
\end{equation}
Substituting $x=y\cosh u$ to remove the square-root singularity at the lower limit, we may then integrate each interval separately. The half-plane inversion assumes a continuum of transverse wave numbers, while a strip of finite width samples only the discrete modes in Eq.~\eqref{eq:strip}. At the width used here, the strip sum and the half-plane integral give normalized drags that differ by less than one part in $10^8$ over the sampled range, so we apply the half-plane inverse directly to the drag values from the simulations.

To bound the contribution from wave numbers beyond $X$, it suffices to assume that $A(x)/x^3$ decreases to zero there. Since its negative derivative is then nonnegative, replacing the decreasing kernel $(x^2-y^2)^{-1/2}$ by its value at $X$ gives an upper bound without a fit to the decay rate. The omitted contribution to $\Sr(q)/(4\eta)$ thus lies between zero and
\begin{equation}
 B_X(y)=\frac{y^4 A(X)}{2X^3\sqrt{X^2-y^2}} .
\end{equation}
The bars in Fig.~\ref{fig:response} bound only this unmeasured tail. The upper bound reaches $0.88\%$ of $R_X$ at $y=10.5$ and exceeds $R_X$ at $y=14.5$. An independent check comes from the direct horizon calculation, which gives $\Sr(q)/(4\eta)=\tau(q)^2$. Relative to this result, the error of $R_X$ remains below $0.97\%$ at the nine half-integer wave numbers from $2.5$ through $10.5$.

To estimate how errors in the measured drags propagate through the derivative, we vary each $\ln A_i$ in turn. For independent fractional drag uncertainties of $1\%$, adding the linear responses $\partial\ln R_X/\partial\ln A_i$ in quadrature gives fractional uncertainties of $0.87$--$1.04\%$ in the reconstructed spectrum at the nine midpoints.

\subsection{Order of two ripples}

To compare two ripples of the same height $a$ whose wave numbers differ by a factor $\lambda>1$, we use the neutral scaling form $\Gamma_k=a^2T^5H(k/T)$. If $H$ is integrable in $\ud\ln x$, rescaling $x$ by $\lambda$ leaves its integral unchanged, so
\begin{equation}
 \int_0^\infty\frac{\dd{x}}{x}\,[H(\lambda x)-H(x)]=0
\end{equation}
for every $\lambda>1$. If the finer ripple exerts more drag when both wavelengths are long compared with the thermal length, this positive difference must be offset by a range of shorter wavelengths over which the coarser ripple exerts more drag. At fixed nonzero density, $\mu/T$ varies along the cooling path, so the rescaling of $k/T$ at neutrality does not establish a reversal there. We test the ordering for a specific pair of ripples in Tab.~\ref{tab:res}.

\section{Static response of the black brane}
\label{app:brane}

\subsection{Radial equation}

To find how much of a boundary perturbation reaches the horizon, we imagine applying a static source $\delta g_{yy}$ of wave number $q$ along $x$. Using the radial coordinate $u=z/z_h$, with $z_h=3/(4\pi T)$ and $f=1-u^3$, we write $H_{tt}$ and $H_{yy}$ for the perturbations of $g_{tt}$ and $g_{yy}$ relative to equilibrium. Both perturbations change under a shift of the radial coordinate, but we can eliminate this dependence by forming the combination
\begin{equation}
 \mathcal Z=H_{yy}-\frac{2f}{2+u^3}\,H_{tt},
 \label{eq:profile}
\end{equation}
which measures the fractional modulation of $g_{yy}$ on surfaces of constant redshift. This invariant is proportional to the static scalar master field of Ref.~\cite{KovtunStarinets2005}. In terms of $Y=(1+u^3/2)\mathcal Z$, the radial ODE is
\begin{equation}
 Y''+\frac{Y'}{u}\!\left[1-\frac{3(2f^2-f+3)}{f(f+3)}\right]
 +\frac1f\!\left[\frac{9u^4}{f+3}-q^2z_h^2\right]\!Y=0 ,
\end{equation}
where primes denote $\ud/\dd{u}$. We numerically integrate from the horizon, where regularity requires $Y'=(1-q^2z_h^2/3)Y$, and normalize the solution at the boundary, where $\mathcal Z$ equals the source. Fig.~\ref{fig:response}(a) shows the resulting profile $\mathcal Z\cos qx$ per unit source. Its amplitude $\mathcal Z$ at the horizon gives the fractional modulation $\tau(q)$ of the horizon metric.

This modulation enters the stress spectrum through Eq.~\eqref{eq:spectrum}. At nonzero density, we determine $\tau$ and $c$ by solving the linearized Einstein--Maxwell equations at fixed $\mu$ with a regular horizon. Varying the order of the radial expansion changes $\Sr$ by less than $10^{-5}$ in relative terms over $0.5\leq q/T\leq40$.

To check the neutral solution, we solve the linearized Einstein equations independently in another gauge, retaining all metric components. At the wave numbers in Fig.~\ref{fig:response}(a), this calculation reproduces $\mathcal Z$ to an absolute error below $10^{-8}$. The resulting $\Sr$ also agrees with an Einstein--Maxwell calculation at $\mu/T=0.01$ to $6\times10^{-6}$ for $q<20T$.

We also evaluate the spectrum directly at the boundary by solving the linearized Einstein--Maxwell equations in ingoing coordinates at $\omega z_h=10^{-8}$, with $26$ Chebyshev intervals in $z$ and $60$ digits, and reading the stress from the renormalized Brown--York tensor. At $\mu/T=5$ and $1.37$, the spectral weights of $T_{\perp\perp}$ and of the energy density agree with Eq.~\eqref{eq:spectrum} to a relative difference below $6\times10^{-11}$ at the sampled wave numbers in $0.5\leq q/T\leq12$ and below $7\times10^{-7}$ at $q=25T$.

\subsection{Large wave number}

For $q\gg T$, a WKB approximation gives the attenuation from the boundary to the horizon. Writing $\kappa=qz_h$ and $Y=A(u)e^{-\kappa\Phi(u)}$, we find that the terms of order $\kappa^2$ in the radial equation give $(\Phi')^2=1/f$. The solution that decays into the bulk has $\Phi'=1/\sqrt f$. At order $\kappa$, we find $A\propto f^{1/4}\exp[-\tfrac12\int\dd{u}\,P(u)]$, where $P$ is the coefficient of $Y'$. Matching this solution to the regular solutions near the boundary and the horizon then fixes the power of $\kappa$ in the amplitude.

Near the boundary, $P\to-2/u$, so for $u\lesssim1/\kappa$ the radial ODE reduces to $Y''-2Y'/u-\kappa^2Y=0$. The decaying solution with unit source is $(1+\kappa u)e^{-\kappa u}$, whose asymptotic form $\kappa u\,e^{-\kappa u}$ for $\kappa u\gg1$ supplies a factor $\kappa$ in the WKB amplitude.

Near the horizon, $f\simeq3(1-u)$ and $P\simeq-1/(1-u)$, so the WKB amplitude $A\propto(1-u)^{-1/4}$ diverges. For $1-u\lesssim1/\kappa^2$, the radial equation reduces to the modified Bessel equation, whose regular solution is $I_0\big(2\kappa\sqrt{(1-u)/3}\big)$. Its large-argument form $\propto\kappa^{-1/2}(1-u)^{-1/4}e^{2\kappa\sqrt{(1-u)/3}}$ matches the WKB solution. With the horizon value fixed by $I_0(0)=1$, this matching supplies a further factor $\kappa^{1/2}$ in the horizon amplitude, giving
\begin{equation}
 \tau(q)\propto(qz_h)^{3/2}e^{-\alpha q/(2T)},
\end{equation}
with
\begin{equation}
 \alpha=2Tz_h\int_0^1\frac{\dd{u}}{\sqrt{1-u^3}}=\frac{\Gamma(\tfrac13)}{2\sqrt\pi\,\Gamma(\tfrac56)}=0.6695,
\end{equation}
where we used $\int_0^1\dd{u}\,(1-u^3)^{-1/2}=B(\tfrac13,\tfrac12)/3$~\cite{Banerjee2020}. The same integral sets the decay of the conductivity at large momentum~\cite{HuangLucas2022}. For a broader treatment of static black-brane perturbations, see Ref.~\cite{Emparan2017}. At fixed $T$ and neutrality, the spectrum thus decays as $\Sr\propto\tau^2\propto q^3e^{-\alpha q/T}$. In the projection of Eq.~\eqref{eq:image}, most of the integral over $p$ comes from $|p|\lesssim\sqrt{kT}$, where $q\simeq k+p^2/2k$. Integrating over this range supplies a factor $\sqrt{kT}$, so $\Sigma_D\propto k^{7/2}e^{-\alpha k/T}$ and the drag on a ripple $a\cos kx$ scales as $\Gamma_k\propto k^2\Sigma_D\propto k^{11/2}e^{-\alpha k/T}$.

For comparison, the large-wave-number decay for free Dirac fermions at a mirror edge comes from the elastic threshold in Eq.~\eqref{eq:dirac}. Near threshold, if we write $E=k/2+\epsilon$ and $p=-k/2+s$, with $|s|\leq\epsilon\ll k$, the integrand reduces to $(k^2/4)\sqrt{(\epsilon+s)/(\epsilon-s)}$, whose integral over $s$ is $\pi\epsilon k^2/4$. Using the thermal weight $-n_F'\simeq e^{-E/T}/T$ gives
\begin{equation}
 \frac{\Gamma_k}{a^2}\simeq\frac{k^4T}{8\pi}\,e^{-k/2T},
\end{equation}
where the exponent follows from the minimum energy $k/2$ of a carrier that can absorb momentum $k$ elastically. The same threshold in Eq.~\eqref{eq:free} gives $\Sr_{\rm free}\propto T^{1/2}q^{3/2}e^{-q/(2T)}$, consistent with the projection. To compare these tails on cooling, however, we must also account for the variation of viscosity with temperature.

\subsection{Moments and fixed density}

For a wall with a short correlation length, we have seen that the drag samples a moment of the stress spectrum. Using polar coordinates in the $(k,p)$ plane, we find that Eq.~\eqref{eq:drag} gives
\begin{equation}
 \Gamma=\frac{5}{16\pi}\,S_d(0)\int_0^\infty\dd{q}\,q^3\,\Sr(q),
 \label{eq:moment}
\end{equation}
which yields $\hat\Gamma=20.1$ upon using the neutral value $\eta/w=1/(4\pi T)$~\cite{KovtunSonStarinets2005}.

As $\mu/T$ grows on cooling at fixed density, the cutoff in the stress spectrum approaches the scale set by $\mu$, so the wave number at which $\Sr$ falls to half its viscous value becomes less sensitive to temperature. For a wall with a short correlation length, the slip length likewise develops a weaker temperature dependence, with its effective exponent $-\ud\ln b/\ud\ln T$ decreasing as $\mu/T$ grows.

\subsection{Competing saddle}\label{app:saddle}

A straight strip also admits a horizonless saddle. Reflecting the strip across its two tensionless branes gives a parent solution with a transverse circle of circumference $2W$, and in the soliton of Ref.~\cite{HorowitzMyers1998} this circle caps off at $z_s=3(2W)/(4\pi)$, with constant Maxwell potential and zero charge. Equating the renormalized grand potential densities of the soliton, $-L^2/(2\kappa^2z_s^3)$, and of the charged black brane, $-L^2(1+Q^2)/(2\kappa^2z_h^3)$, at the same sources gives the crossing width
\begin{equation}
 (WT)_c=\frac{2\pi z_hT}{3(1+Q^2)^{1/3}},
\end{equation}
which is $1/2$ at neutrality and decreases as $\mu/T$ grows. Every channel in this paper is at least $4/T$ wide, so the black brane is the equilibrium throughout. At fixed nonzero charge, Gauss's law excludes the soliton altogether.

\section{Kinetic Dirac fluid}
\label{app:kinetic}

\subsection{Stress spectrum}

To compare the drag on the same ripple in the holographic and Dirac fluids, we calculate the normal-stress spectrum of a neutral Dirac fluid using a relaxation-time model that conserves energy and momentum~\cite{LucasFong2018}. We couple a potential $\phi$ to the energy density and write the deviation of the distribution as $\delta n=-n_F'E\psi(\vartheta)$, where $\vartheta$ is the angle between the velocity and $\mathbf q$. The linearized kinetic equation then reads
\begin{equation}
 (-i\omega+iq\cos\vartheta+\ell_{\mathrm{mfp}}^{-1})\psi+iq\cos\vartheta\,\phi=\ell_{\mathrm{mfp}}^{-1}(\psi_0+\psi_1\cos\vartheta),
\end{equation}
where the angular moments $\psi_0=\langle\psi\rangle$ and $\psi_1=2\langle\psi\cos\vartheta\rangle$ fix the local temperature and drift. The solution at $\omega=0$ is just the static equilibrium $\psi=-\phi$. Expanding to first order in $\omega$ as $\psi=-\phi+\omega\chi$, we use energy conservation to fix the drift through $\langle\chi\cos\vartheta\rangle=-\phi/q$. The remaining condition $\langle\chi\rangle=\chi_0$ is linear in $\chi_0$. Evaluating it with the angular averages $\langle(1+iq\ell_{\mathrm{mfp}}\cos\vartheta)^{-1}\rangle=R^{-1}$ and $\langle\cos\vartheta\,(1+iq\ell_{\mathrm{mfp}}\cos\vartheta)^{-1}\rangle=(1-R^{-1})/(iq\ell_{\mathrm{mfp}})$, where $R=\sqrt{1+q^2\ell_{\mathrm{mfp}}^2}$, gives
\begin{equation}
 \chi_0=-i\ell_{\mathrm{mfp}}\phi\left(\frac{1}{R-1}-\frac{2}{q^2\ell_{\mathrm{mfp}}^2}\right)=-\frac{i\ell_{\mathrm{mfp}}\phi}{R+1}.
\end{equation}
The energy response is then $2w\langle\psi\rangle$. Since conservation equates the zero-frequency spectral weights of the energy density and $T_{\perp\perp}$, the same response gives the stress spectrum $\Sr_{\rm kin}=2w\ell_{\mathrm{mfp}}/(1+R)$.

This expression also follows from the low-frequency slope at fixed $q$ of the normal-stress correlator for a classical massless gas in Eq.~(3.11) of Ref.~\cite{Bajec2024}. The ratio $\Sr_{\rm kin}/4\eta=2/(1+R)$ also gives the scale-dependent (nonlocal) viscosity inferred from the nonlocal conductivity of Ref.~\cite{NazaryanLevitov2024}. Indeed, when all relaxation rates equal $\gamma=v/\ell_{\mathrm{mfp}}$, the continued fraction for that conductivity sums to $\qty(\sqrt{\gamma^2+v^2q^2}-\gamma)/2=(v^2q^2/4\gamma)\,2/(1+R)$. This agreement is nontrivial and relates two different responses, since the conductivity probes transverse flow, while $\Sr$ is defined in the sector that contains sound.

Elastic scattering through momentum $q$ requires a carrier momentum of at least $q/2$. For one band of a single Dirac cone, the collisionless spectrum is
\begin{equation}
 \Sr_{\rm free}(q)=\frac1{2\pi q}\int_{q/2}^\infty\dd{p}\,p^3(-n_F')\sqrt{1-\frac{q^2}{4p^2}},
 \label{eq:free}
\end{equation}
which reduces to $2w/q$ for $q\ll T$ with $w$ the enthalpy density of that band. At neutrality, the positive- and negative-energy bands contribute equally, so summing over one cone doubles both $\Sr_{\rm free}$ and $w$ and leaves their ratio unchanged. When $\ell_{\mathrm{mfp}}T\gg1$, this ballistic limit overlaps with the large-$q\ell_{\mathrm{mfp}}$ limit of the Boltzmann spectrum at $1/\ell_{\mathrm{mfp}}\ll q\ll T$.

\subsection{Drag in the ballistic regime}\label{app:ballistic}

For the ballistic spectrum $\Sr=2w/q$, the projection in Eq.~\eqref{eq:image} gives $\Sigma_D=8w/(3\pi)$, independent of $k$, so the wall shape enters the drag integral of Eq.~\eqref{eq:drag} only through its mean squared slope, giving the friction and slip length
\begin{subequations}
 \label{eq:ballistic}
\begin{align}
 \Gamma&=\frac{8w}{3\pi}\,\langle(\partial_xd)^2\rangle,\\
 b&=\frac{3\pi}{32}\,\frac{\ell_{\mathrm{mfp}}}{\langle(\partial_xd)^2\rangle}.
\end{align}
\end{subequations}
We can also obtain the friction by following a classical particle of momentum $p$ as it reflects specularly from a facet of slope $\delta$. If the particle approaches at an angle $\varphi$, with $0<\varphi<\pi$, the incident flux is proportional to $\sin(\varphi+\delta)$, and the outgoing angle measured from the mean wall is $\varphi+2\delta$. Weighting the tangential momentum transfer by the incident flux and averaging over $\pm\delta$ gives, at second order in the slope,
\begin{equation}
 p\,\big\langle\sin(\varphi+\delta)[\cos\varphi-\cos(\varphi+2\delta)]\big\rangle=4p\,\delta^2\sin\varphi\cos\varphi.
\end{equation}
For a distribution drifting at velocity $U$, the perturbation $\delta n=-n_F'\,pU\cos\varphi$ weights this momentum transfer. The contribution of one band to the force per unit length is
\begin{equation}
 \frac{4\delta^2U}{(2\pi)^2}\int_0^\infty\dd{p}\,p^3(-n_F')\int_0^\pi\dd{\varphi}\,\sin\varphi\cos^2\varphi
 =\frac{8w}{3\pi}\,\delta^2U,
\end{equation}
since $w=\int\dd{p}\,p^3(-n_F')/(4\pi)$ for one band. This recovers the friction in Eq.~\eqref{eq:ballistic}. If we retain the full dependence on $\delta$ in the angular integral, the force is $0.994$ times its quadratic prediction at $\delta=0.1$, and the ratio tends to unity as $\delta\to0$. The model viscosity $\eta=w\ell_{\mathrm{mfp}}/4$ then gives the slip length in Eq.~\eqref{eq:ballistic}.

For a single ripple $a\cos kX$, Eq.~\eqref{eq:ballistic} gives $\Gamma_{\rm bal}=4wa^2k^2/(3\pi)$ in the window $1/\ell_{\mathrm{mfp}}\ll k\ll T$.

\subsection{Cooling a single ripple}\label{app:cooling}

When the height $a$ and wave number $k$ are held fixed on cooling, the viscous slip length $b_{\rm visc}=1/(a^2k^3)$ is independent of temperature. With $x=k/T$ and $A(x)=\Gamma_k/(\eta a^2k^3)=b_{\rm visc}/b_k$, the local activation energy $\Delta_k$ can therefore be read from the logarithmic slope of either the slip length or the normalized drag, as temperature is varied at fixed coupling,
\begin{equation}
 \frac{\Delta_k}{k}=\frac{1}{k}\left.\frac{\partial\ln b_k}{\partial(1/T)}\right|_{k,a}
 =-\frac{\dd\ln A(x)}{\dd{x}} .
 \label{eq:activation}
\end{equation}
For the holographic fluid, the squared horizon amplitude gives $\Sr/(4\eta)\propto(q/T)^3e^{-\alpha q/T}$. Since the mirror projection samples transverse momenta $|p|\lesssim\sqrt{kT}$, dividing the projected spectrum by its viscous value, which is proportional to $k$, supplies a further factor of $x^{-1/2}$. For free Dirac carriers, the threshold integral gives $\Gamma_k/a^2\propto k^4T e^{-x/2}$. We normalize the free drag using a reference viscosity $\eta_{\rm ref}\propto T^2$. The low-temperature asymptotes are
\begin{subequations}
\begin{align}
 A_{\rm holo}(x)&\sim C_{\rm h}x^{5/2}e^{-\alpha x},\\
 A_{\rm free}(x)&\sim C_{\rm f}x e^{-x/2},
\end{align}
\end{subequations}
where $C_{\rm h}$ and $C_{\rm f}$ are positive constants. Taking the derivative in Eq.~\eqref{eq:activation} gives $\Delta_k^{\rm holo}=\alpha k-5T/2+o(T)$ and the collisionless result $\Delta_k^{\rm free}=k/2-T+o(T)$, as in Eq.~\eqref{eq:rates}. The coefficient in $\eta_{\rm ref}$ drops out of the slope.

\begin{table}[tb]
\caption{Activation energy $\Delta_k/k$ for a sinusoidal ripple at a holographic mirror and at a free Dirac mirror, evaluated from the corresponding stress spectra.}
\label{tab:activation}
\begin{ruledtabular}
\begin{tabular}{rcc}
$k/T$ & Holographic & Free Dirac\\
\hline
10 & 0.501 & 0.443\\
15 & 0.548 & 0.454\\
20 & 0.572 & 0.462\\
30 & 0.600 & 0.472\\
\end{tabular}
\end{ruledtabular}
\end{table}

The holographic slope first exceeds $1/2$ at $k/T=9.92$, and Tab.~\ref{tab:activation} compares it with the free Dirac slope. By the crossing, however, the drag has already fallen to a few percent of its Stokes value, so resolving this effect requires a sufficiently sensitive heat measurement; we estimate the size of the signal in graphene in App.~\ref{app:heat-signal}.

\section{Reflecting Dirac edges}
\label{app:edges}

\subsection{Mirror edge of a free Dirac fermion}\label{app:dirac-mirror}

For free Dirac fermions, we can derive Eq.~\eqref{eq:image} directly by relating the stress on a mirror line to the force on the edge of a half-plane. The operators $R_y\psi(x,y)=\sigma_x\psi(x,-y)$ and $R_x\psi(x,y)=\sigma_y\psi(-x,y)$ both commute with $H=\sigma_xp_x+\sigma_yp_y$ and anticommute with one another. At $y=0$, the reflection $R_y$ acts as $\sigma_x$, so restricting its two parity sectors to the half-plane gives the boundary conditions $\sigma_x\psi=\pm\psi$. Since a full-plane eigenstate of definite parity has half its norm in $y>0$, normalizing the half-plane states doubles each matrix element of the stress on the mirror line. The stress $T_{yy}$ is even on this line, so the two sectors contribute independently to its full-plane correlator, whose DC slope is $(\Sigma_++\Sigma_-)/4$ in terms of the half-plane slopes. Since $R_x$ exchanges the sectors and sends $k$ to $-k$, the evenness of the DC slope in $k$ implies that the two half-plane slopes are equal. Each is therefore twice the full-plane value, as in Eq.~\eqref{eq:image}.

We can check this normalization independently using the scattering states of $y>0$ with $\sigma_x\psi=\psi$ at $y=0$. For a ripple of wave number $k>0$, two states of tangential momenta $p$ and $p+k$ and equal energy $E$ have normal momenta of magnitude $\sqrt{E^2-p^2}$ and $\sqrt{E^2-(p+k)^2}$, both of which are real in the positive-energy band for $E\geq k/2$ and $-E\leq p\leq E-k$. The matrix element of $D=T_{yy}$ between them is $[E-p-k/2]\,\psi_{p+k}^\dagger(0)\psi_p(0)$, where the normal derivative has been eliminated with the Dirac equation and the boundary condition. Summing over states and over the two bands then gives the drag of a single neutral cone,
\begin{align}
 \frac{\Gamma_k}{a^2}={}&\frac{k^2}{2\pi^2}\int_{k/2}^\infty\dd{E}\,(-n_F')\int_{-E}^{E-k}\dd{p}\,\big(E-p-\tfrac k2\big)^2\notag\\
 &\times\sqrt{\frac{(E+p)(E+p+k)}{(E-p)(E-p-k)}} .
 \label{eq:dirac}
\end{align}
The drag obtained by inserting the single-band spectrum of Eq.~\eqref{eq:free} into Eqs.~\eqref{eq:drag} and \eqref{eq:image} and summing both bands for one cone agrees with direct integration of Eq.~\eqref{eq:dirac} to a relative difference below $10^{-8}$ at each integer $k/T$ from $1$ to $16$. The factor of two drops out of the logarithmic slopes.

\begin{figure}[!htbp]
\centering\includegraphics[width=\columnwidth]{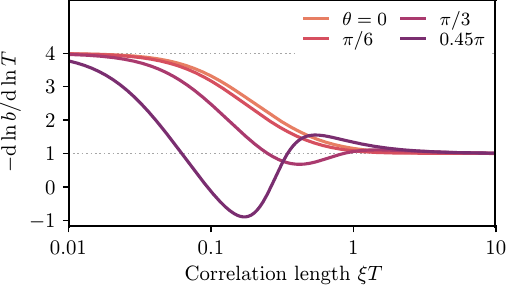}
\caption{Effective temperature exponent of the slip length for reflecting edges of a neutral Dirac fluid with fixed Gaussian roughness of correlation length $\xi\ll\ell_{\mathrm{mfp}}$. The boundary condition $\theta$ gives bound states of velocity $\cos\theta$ when $\theta\neq0$, while dotted lines mark the ballistic and short-texture exponents.}
\label{fig:dirac}
\end{figure}

\subsection{Dependence on the edge}\label{sec:edge-dependence}

To see how the features of the drag depend on the microscopic edge, we can keep the free Dirac Hamiltonian fixed and vary the boundary condition. For $H=\sigma_xp_x+\sigma_yp_y$, the spinor boundary conditions $M_\theta\psi=\psi$, with $M_\theta=\cos\theta\,\sigma_x+\sin\theta\,\sigma_z$, describe a family of perfectly reflecting edges~\cite{AkhmerovBeenakker2008,DonisVelaBeenakker2025}, all of which conserve tangential momentum when the walls are straight.

At the mirror, $\theta=0$, the force matrix elements between half-plane scattering states reproduce Eq.~\eqref{eq:image}. For $0<\theta<\pi/2$, the edge also binds states that move along it with velocity $\cos\theta$. In graphene, for example, terminating the honeycomb lattice generically gives the zigzag condition $\theta=\pi/2$~\cite{AkhmerovBeenakker2008}, while next-nearest-neighbour hopping or edge reconstruction leaves slow bound states with $\cos\theta\simeq0.1$--$0.2$~\cite{vanOstaay2011}. Eq.~\eqref{eq:drag} assumes that collisions make these states drift with the fluid. When roughness scatters the states faster than collisions restore their drift, their contribution to the drag falls to about $\cos^2\theta/5$ of its value for states drifting with the fluid, as we show below.

For a single fine ripple, scattering between the continuum and the bound states lowers the limiting activation energy to $k\cos\theta/(1+\cos\theta)$. At $\theta=\pi/2$, the bound band is flat and decouples, leaving the threshold at $k/2$, although the local slope approaches it from above, as shown in Fig.~\ref{fig:freezeout}(b). A slope above $k/2$ at a single temperature is therefore not decisive, but on cooling the flat-band slope falls toward $k/2$ while the holographic one rises toward $\alpha k$. Within this family, edge states can lower the limiting activation energy, but never raise it above $k/2$.

The ballistic drag in Eq.~\eqref{eq:ballistic} has the same prefactor for every $\theta$ as $k/T\to0$. The edges also share the short-texture power law of Eq.~\eqref{eq:short}, which follows from scale invariance when $\xi T$ is small compared with unity and, for a dispersing edge band, with $\cos\theta$. In this limit, the prefactor depends on the edge. Writing $\Gamma=\hat\Gamma\,S_d(0)\,wT^3$ for short texture, we give the prefactors in Tab.~\ref{tab:edges}, including the flat-band result that reproduces the kinetic calculation of Ref.~\cite{Kiselev2019}.

Between these limits, the bound states can change even the sign of the temperature exponent of the slip length (Fig.~\ref{fig:dirac}). Ripples scatter carriers between bulk and bound states at wave numbers up to about $T/\cos\theta$, well beyond the cutoff for scattering within the bulk when the edge band is slow. On cooling, this additional drag lowers the exponent before edge scattering is itself cut off. The exponent reaches $0.68$ for $\theta=\pi/3$ and $-0.90$ for $\theta=0.45\pi$, so that in the latter case the slip length decreases on cooling through part of the crossover. In each case, the exponent returns to unity for $\xi T\gtrsim2$, so within this family the plateau is a property of the fluid, whereas the approach to the $T^{-4}$ law does depend microscopically on the edge.

\subsection{Edges with bound states}

To compute the force for a general reflecting edge, we write $c=\cos\theta$ and $s=\sin\theta$, so that $M_\theta=c\,\sigma_x+s\,\sigma_z$ at the straight wall. When the edge has ripples, we hold $\theta$ fixed and replace $\sigma_x$ by the projection of $\boldsymbol\sigma$ on the local tangent. All spinors at $y=0$ are proportional to the eigenvector of $M_\theta$ with eigenvalue one, and the matrix element of the force becomes
\begin{equation}
 D_{p'p}=\big[E-c(p+p')/2\big]\,\psi^\dagger_{p'}(0)\psi_p(0).
 \label{eq:vertex}
\end{equation}
The same vertex follows from perturbing the boundary condition at $y=h(x)$, where the translation of the edge contributes $E-cp$ and the rotation of its tangent contributes $-ck/2$. The continuum states have weight $\sqrt{E^2-p^2}/(\pi|E-cp|)$ at the wall per unit energy for $|E|>|p|$. For $0<\theta<\pi/2$, there is also a bound state for each $p>0$, with wave function proportional to $e^{-psy}$, energy $cp$, and weight $2ps\,\delta(E-cp)$~\cite{AkhmerovBeenakker2008,DonisVelaBeenakker2025}. With $\nu_p(E)$ the sum of these weights, the drag of one cone is
\begin{align}
 \frac{\Gamma_k}{a^2}={}&\frac{k^2}4\int\dd{E}\,(-n_F')\int\dd{p}\;\nu_p(E)\,\nu_{p+k}(E)\notag\\
 &\times\big[E-c(p+k/2)\big]^2 .
 \label{eq:theta}
\end{align}
At $\theta=0$, the bound states disappear, and this reduces to Eq.~\eqref{eq:dirac}.

For $k\ll T$, the vertex cancels the denominators of the two continuum weights, so that $c$ drops out and Eq.~\eqref{eq:theta} gives $(k^2/2\pi^2)\int\dd{E}(-n_F')\int_{-E}^E\dd{p}\,(E^2-p^2)$, which is Eq.~\eqref{eq:ballistic} for a sinusoid. Writing $p_b$ for the tangential momentum of a bound state, transitions between the bound and continuum states contribute
\begin{align}
 \frac{\Gamma_k^{\rm edge}}{a^2}={}&\frac{csk^3}{8\pi}\int_{k/(1+c)}^{k/(1-c)}\!\dd{p_b}\,p_b[-n_F'(cp_b)]\notag\\
 &\times\sqrt{c^2p_b^2-(p_b-k)^2},
 \label{eq:edge}
\end{align}
which vanishes as $k^6$ in the long-wavelength limit. At $k=0.01T$, the full numerical drag agrees with Eq.~\eqref{eq:ballistic} to $3.2\times10^{-5}$ for $\theta=0$, $\pi/6$, and $\pi/3$.

For $k\gg T$, Eq.~\eqref{eq:edge} decays as $\exp[-ck/((1+c)T)]$, more slowly than the bulk threshold $e^{-k/2T}$. Since two bound states in a dispersing band cannot exchange a nonzero $k$ at equal energy, transitions between the band and the continuum set the limiting activation energy $ck/(1+c)$.

At the endpoint $\theta=\pi/2$, the band is flat, and its force matrix element vanishes, so we can determine how the local slope approaches its limit from the continuum alone. Setting $E=k/2+\epsilon$ and $p=-k/2+t$ in Eq.~\eqref{eq:theta}, the continuum integrand in $p$ is proportional to $\sqrt{\epsilon^2-t^2}\,[k+\epsilon+O(\epsilon^2/k)]$ over $|t|\leq\epsilon$. The integral over $t$ gives a factor $\pi\epsilon^2/2$, and thermal averaging of the next term gives a relative correction $3T/k$. Hence $A(x)\propto e^{-x/2}[1+3/x+O(x^{-2})]$, giving $\Delta_k/k=1/2+3/x^2+O(x^{-3})$. The local slope at this edge is $0.521$ at $k/T=10$ and $0.511$ at $15$, approaching $1/2$ from above even though carriers absorb the ripple elastically. A scan over the edge angle, refined near $\pi/2$, finds its largest slope at the flat-band endpoint, where it is $0.511$ at $k/T=15$. The holographic value at the same wave number is $0.548$. Thus the distinction between the free and holographic fluids across this family of terminations lies in the asymptotic exponential decay rate.

To obtain the prefactor $\hat\Gamma$ of the short-texture law in Tab.~\ref{tab:edges}, we integrate Eq.~\eqref{eq:theta} over $k$ with a flat height spectrum. As $\theta\to\pi/2$, the continuum contribution approaches $16.4$, in agreement with the scattering kernel of Ref.~\cite{Kiselev2019} and with the result of setting $c=0$ from the outset. The contribution of the bound states grows as their velocity $c$ decreases, because they can absorb larger wave numbers, up to $k\sim T/c$, so the short-texture law then requires a texture with $\xi T\ll c$.

For a Gaussian wall, the drag is the integral of $\Gamma_k/a^2$ from Eq.~\eqref{eq:theta} over $k$ with weight $e^{-k^2\xi^2/2}$. With $\eta\propto T^2$, that is, at fixed $\ell_{\mathrm{mfp}} T$ and for $\xi\ll\ell_{\mathrm{mfp}}$, the effective exponent of the slip length is $-\ud\ln b/\ud\ln T=4-\langle k^2\xi^2\rangle$, where each wave number is weighted by its contribution to the drag. Fig.~\ref{fig:dirac} shows that, for $\theta\leq\pi/6$, this exponent falls monotonically from four to one as $\xi T$ increases. For $\theta=\pi/3$ and $0.45\pi$, it has minima of $0.68$ at $\xi T=0.42$ and $-0.90$ at $\xi T=0.17$. These minima are unchanged to three digits when the orders of the quadratures in energy, angle, and $k$ are increased and the range of $k$ is extended from $300T$ to $800T$. The exponent lies within $0.13$ of one at $\xi T=2$ for all four edges.

\begin{table}[htb]
\caption{Prefactor $\hat\Gamma=\Gamma/[S_d(0)wT^3]$ of the drag of short texture for different fluids and edges. For free Dirac fermions, $\Gamma$ and $w$ are those of any number of identical cones.}
\label{tab:edges}
\begin{ruledtabular}
\begin{tabular}{lccc}
Fluid and edge & Continuum & Bound states & Total\\
\hline
Dirac, $\theta=0$ (mirror) & $40.99$ & $0$ & $40.99$\\
Dirac, $\theta=\pi/12$ & $29.89$ & $16.57$ & $46.46$\\
Dirac, $\theta=\pi/6$ & $23.69$ & $45.55$ & $69.23$\\
Dirac, $\theta=\pi/4$ & $20.04$ & $127.5$ & $147.6$\\
Dirac, $\theta=\pi/2$ & $16.40$ & $0$ & $16.40$\\
Holographic, mirror & --- & --- & $20.11$\\
\end{tabular}
\end{ruledtabular}
\end{table}

\subsection{Bound states that lag behind the drift}

Eq.~\eqref{eq:theta} also assumes that the bound states drift with the fluid. To see when they do, we write $S_d(k)$ for the height spectrum and consider a bound state of energy $E$ and momentum $p_b=E/c$. Since two bound states cannot exchange momentum at equal energy, the roughness scatters it only into the continuum at the rate
\begin{equation}
 \gamma_r(E)=2p_bs\int_{-E}^{E}\!\dd{p}\,S_d(p_b-p)\,\nu_p(E)\big[E-c(p+p_b)/2\big]^2 ,
 \label{eq:gammar}
\end{equation}
where $\nu_p$ contains the continuum alone. We write $\delta n=-n_F'\psi$ for the bound states, take the continuum to drift, $\psi=Up$, and let collisions relax the bound states toward the drift at a rate $\gamma$. Balancing the two scattering processes gives the steady-state occupation through
\begin{equation}
 \psi_b=U\,\frac{\gamma\,p_b+\gamma_r\langle p\rangle}{\gamma+\gamma_r},
\end{equation}
where $\langle\cdot\rangle$ averages over the final states of Eq.~\eqref{eq:gammar}. The resulting contribution to the drag on the wall is
\begin{align}
 \Gamma^{\rm edge}={}&\int_0^\infty\!\frac{\dd{E}}{2\pi c}\,(-n_F')\,\gamma_r\notag\\
 &\times\Big[\langle(p-\langle p\rangle)^2\rangle+\frac{\gamma\,(p_b-\langle p\rangle)^2}{\gamma+\gamma_r}\Big].
 \label{eq:lag}
\end{align}
When $\gamma\gg\gamma_r$, collisions restore the drift before the roughness scatters the bound state, and Eq.~\eqref{eq:lag} recovers the bound-state part of Eq.~\eqref{eq:theta}. The two quadratures agree to $10^{-6}$. When $\gamma\ll\gamma_r$, only the variance of $p$ survives, and $\Gamma^{\rm edge}$ falls to a fraction of its fast-collision value, between $0.75$ and $1.25$ times $\cos^2\theta/5$ for $\cos\theta=0.16$ to $0.71$ and $0.05\leq\xi T\leq1$. The order in which we take collisions and roughness to zero therefore matters. For the bound-state drag considered above, we take the roughness to zero at fixed $\ell_{\mathrm{mfp}}$.

\subsection{Graphene edges and the size of the heat signal}\label{app:heat-signal}

To estimate the drag in graphene, we first need the velocity of its bound states. For a zigzag edge with next-nearest-neighbour hopping $t'$, the Dirac boundary condition gives a bound state of velocity $v\sin\vartheta$ with $\tan(\vartheta/2)=t'/t$~\cite{vanOstaay2011}, so $\cos\theta=\sin\vartheta$ is $0.198$ for $t'/t=0.1$. A tight-binding ribbon of $1500$ chains gives $0.199$. Reconstructed zigzag edges have $\vartheta=0.150$ or $0.097$ for two parametrizations~\cite{vanOstaay2011}. We therefore consider $0.1\leq\cos\theta\leq0.2$.

For a Gaussian wall, we use $v=10^6$~m/s and take $\ell_{\mathrm{mfp}} T=1.5$, between the values inferred from the mean free paths of Refs.~\cite{Crossno2016} and~\cite{Kiselev2019}. When collisions are fast, the slip length scales in proportion to $\ell_{\mathrm{mfp}} T$. Since slow bound states carry momenta of order $T/c$, collisions transferring momenta of order $T$ need about $1/c^2$ events to change them. We therefore take $\gamma$ to be either $v/\ell_{\mathrm{mfp}}$ or $c^2v/\ell_{\mathrm{mfp}}$. The mean of $\gamma_r/T$, weighted by the lag term in Eq.~\eqref{eq:lag}, is at most $10^{-3}$ for $\drms=1$~nm and $\xi=10$~nm at $60$ to $100$~K. Choosing the smaller collision rate raises the slip length by at most $4\%$. For $\drms=3$~nm and $\xi=10$~nm, the increase is at most $30\%$. Expanding in the height also requires $p_b\drms\ll1$, with a typical value of $0.2$ for $\drms=1$~nm and $0.3$ to $0.7$ for $\drms=3$~nm.

In a channel of width $W$ in which the bulk relaxes momentum at a rate $v/\ell_{\rm mr}$, the heat current falls below that of a channel without walls by the fraction
\begin{equation}
 \frac{2D}{W}\,\frac{\tanh(W/2D)}{1+(b/D)\tanh(W/2D)},\qquad D=\tfrac12\sqrt{\ell_{\mathrm{mfp}}\,\ell_{\rm mr}} .
 \label{eq:share}
\end{equation}
For the sinusoidal wall of Sec.~\ref{sec:freezeout-resolved}, we can estimate the size of the heat signal by putting the holographic slip length $b_k=1/[a^2k^3 A(k/T)]$ into Eq.~\eqref{eq:share}. Using the holographic viscosity in the viscous length $D$ gives $D^2=\ell_{\rm mr}\hbar v/(4\pi k_{\rm B}T)$ with units restored. For the channel in Tab.~\ref{tab:sinusoidal-heat}, the slip length rises on cooling, and the fraction of heat current lost to the walls falls by nearly an order of magnitude. At $40$~K, even a smaller ripple of longer wavelength could produce comparable drag. For example, from Eq.~\eqref{eq:drag}, a second sinusoid at $k/2$ would contribute equally at this temperature if its amplitude were $a[8A(k/T)/A(k/(2T))]^{1/2}\simeq0.42$~nm.

\begin{table}[htb]
\caption{Holographic slip length and heat-current loss for sinusoidal walls of amplitude $a=1$~nm and period $80$~nm, with $W=1\,\mu$m, $\ell_{\rm mr}=1.5\,\mu$m, and $v=10^6$~m/s.}
\label{tab:sinusoidal-heat}
\begin{ruledtabular}
\begin{tabular}{ccc}
$T$ (K) & $b_k$ ($\mu$m) & Heat-current loss \\
\hline
$60$ & $63$ & $0.048\%$\\
$40$ & $881$ & $0.0052\%$\\
\end{tabular}
\end{ruledtabular}
\end{table}

For the Gaussian walls, we use the largest of the three values reported for Dirac-fluid samples, $\ell_{\rm mr}=1.5\,\mu$m~\cite{Crossno2016}, at which $D$ falls from $0.27$ to $0.21\,\mu$m between $60$ and $100$~K. Tab.~\ref{tab:graphene} gives the slip length and the fraction of heat current lost to the walls for $\gamma=v/\ell_{\mathrm{mfp}}$. With $\drms=1$~nm and $\xi=10$~nm, the slip length at $\cos\theta=0.15$ changes by $13\%$ between $60$ and $100$~K, while it falls by a factor of five at a mirror edge. The bound states are therefore visible through a slip length that is much shorter and much less dependent on temperature, but the fraction of the heat current that they remove is small. A steeper wall than those in Tab.~\ref{tab:graphene}, with $\drms=3$~nm and $\xi=10$~nm, removes $15$ to $31\%$ of the heat current for edges with $\cos\theta=0.1$ to $0.2$, although at this wall height the expansion is at the limit of its validity. These estimates assume that the edge is otherwise reflecting and does not mix the valleys. They depend on the tail of $S_d$ at $k\sim2/\xi$, and they neglect the modification of the spectrum of free fermions by collisions, which is uncontrolled at $\ell_{\mathrm{mfp}} T$ of order one.

\begin{table}[!htbp]
\caption{Slip length of rough graphene edges in micrometres, and, in parentheses, the percentage by which the walls reduce the heat current in a channel of width $1\,\mu$m, at $60$ and $100$~K.}
\label{tab:graphene}
\begin{ruledtabular}
\begin{tabular}{lcccc}
 & \multicolumn{2}{c}{$\drms=1$, $\xi=10$ nm} & \multicolumn{2}{c}{$\drms=3$, $\xi=20$ nm}\\
Edge & $60$ K & $100$ K & $60$ K & $100$ K\\
\hline
$\theta=0$ (mirror) & 125 (0.1) & 23 (0.4) & 12 (1.2) & 3.4 (2.4)\\
$\cos\theta=0.2$ & 2.1 (6.1) & 1.6 (4.7) & 1.5 (8.0) & 2.0 (3.9)\\
$\cos\theta=0.15$ & 1.7 (7.3) & 1.9 (4.1) & 2.0 (6.4) & 2.8 (2.9)\\
$\cos\theta=0.1$ & 1.8 (6.9) & 3.2 (2.5) & 3.6 (3.7) & 4.1 (2.0)\\
$\theta=\pi/2$ & 291 (0.0) & 49 (0.2) & 25 (0.6) & 5.9 (1.4)\\
\end{tabular}
\end{ruledtabular}
\end{table}

\section{Thermal analyticity and finite \texorpdfstring{$N$}{N}}
\label{app:thermal}
\label{sec:finite-n}

The $T^{-4}$ law requires that $x^2\hat\Sigma(x)$ be integrable. For an edge that preserves the relativistic spectrum condition along its length, thermal analyticity suggests why the large-momentum tail should satisfy this requirement~\cite{Bros1994,Banerjee2020}. A transition between states $m$ and $n$ that transfers momentum $k$ enters the Euclidean correlator halfway around the thermal circle with weight $\exp[-(E_n+E_m)/(2T)]$, where $E_m$ and $E_n$ are the state energies, and $E_n+E_m\geq|k|$. The corresponding large-momentum bound concerns the spectral weight within a fixed low-frequency window, suggesting decay at least as fast as $e^{-s|k|}$ for every $s<1/(2T)$. If no exponentially narrow peak develops at zero frequency as $|k|/T$ grows, we can apply this argument to the DC slope. For a tail with a smooth power prefactor, the limiting value of $\Delta_k/k$ must then be at least $1/2$, while its value at finite $k/T$ remains sensitive to that prefactor. The dispersing bound states in Eq.~\eqref{eq:edge} break the spectrum condition along the edge, allowing a slower exponential. In each example, the explicit DC spectrum gives a convergent integral.

Throughout the holographic calculation, we have taken the classical gravity limit, in which the number of degrees of freedom scales as $N^2$. If a correction with relative weight $1/N^2$ carries the slower tail $e^{-x/2}$, its ratio to the classical contribution grows as $e^{(\alpha-1/2)x}/N^2$ up to powers of $x$. Equating the exponential factors then gives $k/T\sim\ln N^2/(\alpha-1/2)\simeq6\ln N^2$. Determining the prefactor and its powers of $x$ requires a quantum calculation, but we can already see that the interval between the estimated crossover and $k/T\simeq10$ is parametrically wide only at large $N$.

\section{Width lost by the incoherent current}
\label{app:width}

At neutrality, the electrical width lost to each wall is $\delta_J=\delta_J^{\rm cl}+\delta_J^{\rm mod}$, where $\delta_J^{\rm cl}$ is given by Eq.~\eqref{eq:width-map} and $\delta_J^{\rm mod}$ is the second-order difference between the conformal modulus of the horizon and that of the sample. In the coordinates that straighten the wall, the horizon is conformally flat at first order, since the source changes its metric only transversely to each wave vector and the longitudinal part is a change of coordinates. An Ohmic current at zero velocity sees the horizon metric $h_{ij}$ only through the conformally invariant combination $h_{ij}/\sqrt h$, so its resistance first changes at second order.

To find the change, consider a boundary metric $e^{\epsilon\cos qx}\delta_{ij}$ at neutrality, and write the bulk metric as $-N^2\dd{t}^2+M^2\dd{z}^2+e^{2B}\dd{x}^2+e^{2C}\dd{y}^2$ in a radial gauge in which the first variation of $NM$ vanishes. The equation $R^x{}_x-R^y{}_y=0$ then makes $B-C$ vanish at first order, and averaging the equation over $x$ at second order gives
\begin{equation}
 \partial_z\!\left(\frac f{z^2}\,\gamma'\right)=-\frac{q^2n^2}{z^2},
\end{equation}
where $\gamma=\langle B-C\rangle/\epsilon^2$ and $n(z)$ is the amplitude of $\delta\ln N$ per unit $\epsilon$. With $\gamma(0)=0$ and a regular horizon, the relative change in the resistance along $x$ is $\epsilon^2K(q)$, where
\begin{equation}
 K(q)=q^2\int_0^{z_h}\!\dd{z}\,\frac{n(z)^2}{z^2}\int_0^z\!\dd{v}\,\frac{v^2}{f(v)},
 \label{eq:modulus}
\end{equation}
so that the linear lapse response of the planar brane suffices to compute the second-order change in resistance. For the Weyl source of Eq.~\eqref{eq:weyl}, rotating the shear for each wave vector into the channel axis gives a factor $(k^2-p^2)/q^2$, and dividing the resulting change in resistance equally between the two walls gives
\begin{equation}
 \delta_J^{\rm mod}=16\int\frac{\dd{k}}{2\pi}\,k^4S_d(k)\int\frac{\dd{p}}{2\pi}\,K(q)\,\frac{k^2-p^2}{q^6}.
\end{equation}
The kernel rises monotonically with $q$. A direct quadratic calculation of the neutral horizon agrees with it to an absolute error of $1.7\times10^{-7}$ for $2\leq q/T\leq32$.

At $q\gg T$, the lapse responds only close to the boundary, where $n=-qz\,e^{-qz}/4$ and $f=1$, so that $K\to\int_0^\infty\dd{v}\,v^3e^{-2v}/48=1/128$. For a fine sinusoidal ripple, the integral over $p$ then gives $\delta_J^{\rm mod}/\delta_J^{\rm cl}=2K(\infty)=1/64$. For a Gaussian wall, $\delta_J/\delta_J^{\rm cl}$ lies within $0.02\%$ of unity for $\xi T\geq0.3$ and increases to $1.014$ at $\xi T=0.03$.

\section{Numerical methods and checks}
\label{app:numerics}

\subsection{Equilibria and coefficients}

We specify a channel by the outline of its two walls on the sample, which we take to be periodic along the channel, and by the temperature $T$ and chemical potential $\mu$. In our numerical calculations, we take $L=g_F^2=1$ and $\kappa^2=1/2$. We seek static solutions of the full nonlinear Einstein--Maxwell equations whose fields depend on both directions of the sample and on the depth $z$.

The static Einstein equations are not elliptic as they stand, because of their gauge freedom, so we solve the Einstein--DeTurck equations, in which a term built from the difference between the Christoffel symbols of the metric and those of a fixed reference metric fixes the gauge and makes the problem elliptic~\cite{Headrick2010,Dias2016}. We construct the reference metric by pulling the planar charged black brane back to coordinates that follow the walls, so that each brane lies on a coordinate surface. At the conformal boundary, we impose a flat physical metric and a uniform $A_t=\mu$, while at the horizon we require regularity at temperature $T$. On each rippled brane, the boundary conditions are $K_{ab}=0$ and $n_MF^{Ma}=0$.

We discretize the fields pseudospectrally, with Fourier modes along the channel and Chebyshev polynomials on patches in the transverse and radial directions. Newton's method with a preconditioned Krylov solver finds the equilibrium~\cite{HolograpyCode}. After each solve, we check the original Einstein and Maxwell equations, the DeTurck vector, and the brane conditions on independently refined grids, retaining an equilibrium only if the largest defect in the dimensionless Einstein equations is below $10^{-3}$.

On the resulting horizon, we minimize the dissipated power in Eq.~\eqref{eq:device-power} at prescribed fluxes over the stream functions for the horizon velocity and charge current, using a grid chosen independently of the equilibrium. Away from the walls, the velocity profile is parabolic, so extrapolating it to the mean wall position gives both the drift $U$ and the traction $\sigma_w$ there. The difference between the measured charge flux and the flux carried by the extrapolated flow then gives the excess current $\delta I$ per wall. Repeating the calculation for two independent pairs of fluxes determines the coefficients in
\begin{subequations}
\begin{align}
 \sigma_w&=\Gamma_{UU}U+\Gamma_{UJ}J,\\
 -g_F^2\,\delta I&=\Gamma_{UJ}U+\Gamma_{JJ}J,
\end{align}
\end{subequations}
where $J$ is the incoherent current density in the interior and $\delta_J=\Gamma_{JJ}/g_F^2$ is the width lost per wall. At neutrality, charge conjugation makes the cross coefficient vanish. For the fits, we average the interior profiles along the channel at fixed physical height. For the random, steep, and nonzero-density channels, we use points at least $2/T$ from the mean walls, where the velocity profile is numerically observed to be parabolic to $10^{-6}$.

\subsection{Freeze-out in a channel with sinusoidal walls}\label{app:freezeout-checks}

To measure how the ripple drag falls on cooling, we take a strip with two sinusoidal walls at $\mu=0$ and hold $kW=60$ and $ka=0.05$ fixed through the fourteen temperatures $k/T=2,3,\ldots,15$. At each temperature, we fit the interior velocity over $|Y|\leq W/6$, where $Y$ is the physical distance from the midline, to extract the friction per wall $\Gamma_{UU}$ in units of $\eta a^2k^3$. Fig.~\ref{fig:freezeout}(b) shows the negative slope of the logarithm of this normalized drag against $k/T$, evaluated at each interval midpoint near the crossing. Across all thirteen intervals, the slopes differ from the strip prediction of Eq.~\eqref{eq:strip} by at most $2.5\times10^{-4}$, and the drag agrees to within $0.16\%$.

To check that the crossing is not an artifact of the channel or its numerical resolution, we repeated the calculation at $k/T=8$, $10$, and $12$ while varying the ripple height, strip width, equilibrium resolution, horizon grid, and fit range. Tab.~\ref{tab:freezeout-convergence} summarizes the changes, with the slope comparisons made on the common intervals $8$--$10$ and $10$--$12$. The independently evaluated Einstein defect is below $2.6\times10^{-4}$, and the parameter sweeps and data are available with the figure scripts~\cite{PatternedEdgesCode}.

\begin{table}[htb]
\caption{Convergence checks for the sinusoidal-wall drag at $k/T=8$, $10$, and $12$. Slope changes are absolute changes in $\Delta_k/k$; drag changes are relative.}
\label{tab:freezeout-convergence}
\begin{ruledtabular}
\begin{tabular}{p{0.57\columnwidth}p{0.29\columnwidth}}
Change & Maximum change \\
\hline
Halve ripple height & $8.7\times10^{-5}$ (slope)\\
Order $10\to12$, longitudinal points $13\to17$ & $1.4\times10^{-5}$ (slope)\\
Widen strip to $kW=90$ & $8.3\times10^{-7}$ (slope)\\
Refine horizon grid & $<6\times10^{-6}$ (drag)\\
Narrow fit to $|Y|\leq W/8$ & $<1.4\times10^{-6}$ (drag)\\
\end{tabular}
\end{ruledtabular}
\end{table}

\subsection{Momentum-absorbing walls}\label{app:axion}

Even a weak corrugation allows the wall to absorb momentum from the fluid, but a wall that appears smooth on the scale of the ripple could also absorb momentum through roughness on much shorter scales. To see whether the ripple drag remains visible against such a background, we model friction at a straight wall by anchoring a massless scalar (axion) field $\chi$ on each insulating brane. We fix its boundary source to $\chi_{(0)}=k_W x$, with $x$ measured along the channel axis, so that the straight and rippled walls have the same source gradient per unit projected length. On the brane with induced metric $h_{ab}$, we solve $\nabla_h^2\chi=0$ subject to regularity at the horizon and periodicity of the correction to $k_W x$. The scalar stress enters the equilibrium through the boundary condition on the brane,
\begin{equation}
 K_{ab}=L\left(\partial_a\chi\,\partial_b\chi
 -\tfrac14 h_{ab}h^{cd}\partial_c\chi\,\partial_d\chi\right).
\end{equation}
A fluid moving past the anchored scalar therefore loses momentum even at a straight wall. The corresponding contribution to the dissipated power in Eq.~\eqref{eq:device-power} is
\begin{equation}
 \mathcal P_{\rm wall}=\frac{L}{\kappa^2}\sum_{\rm walls}
 \int \ud\ell_h\,\bigl(v^x\partial_x\chi_h\bigr)^2 ,
\end{equation}
where $\ud\ell_h$ is proper length along the wall at the horizon and $\chi_h$ is the horizon value of the equilibrium scalar. The same construction could be used to study other degrees of freedom localized on the wall.

\begin{figure}[!htbp]
\centering\includegraphics[width=\columnwidth]{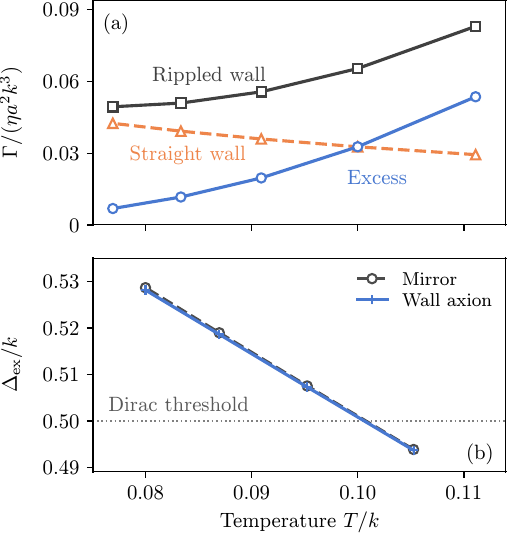}
\caption{At neutrality, the same scalar source is anchored on straight and rippled walls. (a) Drag per wall, normalized by $\eta a^2 k^3$; the straight-wall and excess drags coincide near $k/T=10$. (b) Activation energies of the excess drag (crosses) and mirror ripple drag (circles), evaluated at each slope's midpoint in $k/T$ and plotted against $T/k$ as in Fig.~\ref{fig:freezeout}(b). Both rise through $k/2$ on cooling (right to left).}
\label{fig:wall-axion}
\end{figure}

To isolate the drag due to the ripple, we compare the two strips at the same temperature, mean width ($kW=60$), chemical potential $\mu=0$, and source gradient $k_W/k=0.004137$. The rippled strip has $ka=0.05$, and in both strips we extract the drag per wall from the same fit to the central velocity profile. At $x_i=k/T_i$, the normalized excess drag is then
\begin{equation}
 A_{\rm ex}(x_i)=\frac{\Gamma_{UU}^{\rm ripple}(T_i)-\Gamma_{UU}^{\rm straight}(T_i)}{\eta(T_i) a^2 k^3}.
 \label{eq:axion-excess}
\end{equation}
We obtain $\Delta_{\rm ex}/k$ from $\ln[A_{\rm ex}(x_i)/A_{\rm ex}(x_{i+1})]/(x_{i+1}-x_i)$. Near $k/T=10$, the straight-wall drag is comparable to the excess, so the background masks the activation slope in the total drag. After subtraction, the excess slope rises through $1/2$ and continues to rise on cooling (Fig.~\ref{fig:wall-axion}).

We check the excess slope against changes in the equilibrium, the independently chosen horizon grid, the fit range, and the ripple height. Tab.~\ref{tab:axion-convergence} shows the effect of refining the equilibrium and halving the ripple height at fixed source gradient. On the original equilibria, refining the horizon grid from $17\times48$ to $25\times70$ or narrowing the fit from $|Y|\leq W/6$ to $|Y|\leq W/8$ changes either slope by less than $2\times10^{-6}$.

\begin{table}[htb]
\caption{Checks on the excess-drag slope $\Delta_{\rm ex}/k$ for momentum-absorbing walls. The equilibrium refinement raises the polynomial order from $10$ to $12$ and the longitudinal resolution from $13$ to $17$ points; the height is halved at fixed source gradient.}
\label{tab:axion-convergence}
\begin{ruledtabular}
\begin{tabular}{p{0.43\columnwidth}cc}
Variation (interval in $k/T$) & Original & Modified \\
\hline
Equilibrium ($10$--$11$) & $0.50728$ & $0.50729$\\
Equilibrium ($11$--$12$) & $0.51860$ & $0.51862$\\
Ripple height ($10$--$12$) & $0.51294$ & $0.51290$\\
\end{tabular}
\end{ruledtabular}
\end{table}

\subsection{Random walls}\label{app:random}

For the channels in Fig.~\ref{fig:walls}, the drag falls on cooling, while the electrical width lost to the wall stays close to its classical value. To obtain these results, we choose $\mu/T=0.01$, where the stress spectrum differs from its neutral value by less than $10^{-5}$. We construct the random wall from eight harmonics, $n=1,\ldots,8$, of the wave number $k_0=1/(2\xi)$, with independent random phases and amplitudes proportional to $e^{-n^2k_0^2\xi^2/4}$. Normalizing the rms height to $0.03\,\xi$ gives an rms slope of $0.034$. We keep this outline fixed at nine temperatures and take the larger of $12\,\xi$ and $6/T$ for the channel width. Tab.~\ref{tab:random} compares the drag and lost width from the simulations with their second-order predictions, using the even transverse modes of Eq.~\eqref{eq:strip} for the drag.

The largest Einstein defect is $2.2\times10^{-4}$. Increasing the number of longitudinal grid points from $33$ to $49$ changes the coefficients by less than $10^{-7}$.

\begin{table}[!htbp]
\caption{Drag and lost width for a random wall from Einstein--Maxwell simulations and from the expansion to second order in wall height. We give the drag relative to its viscous value and the lost width relative to Eq.~\eqref{eq:width-map}. The second-order width includes the effects of the second wall and the horizon modulus.}
\label{tab:random}
\begin{ruledtabular}
\begin{tabular}{ccccc}
 & \multicolumn{2}{c}{Drag} & \multicolumn{2}{c}{Width}\\
$\xi T$ & Simulation & Second order & Simulation & Second order\\
\hline
1.50 & 0.8988 & 0.8978 & 0.9986 & 1.0011\\
1.00 & 0.8035 & 0.8025 & 0.9986 & 1.0011\\
0.70 & 0.6718 & 0.6709 & 0.9985 & 1.0010\\
0.50 & 0.5099 & 0.5092 & 0.9984 & 1.0010\\
0.35 & 0.3248 & 0.3246 & 0.9974 & 0.9999\\
0.25 & 0.1773 & 0.1775 & 0.9978 & 1.0003\\
0.18 & 0.0821 & 0.0823 & 0.9989 & 1.0014\\
0.13 & 0.0327 & 0.0328 & 1.0010 & 1.0035\\
0.10 & 0.0143 & 0.0143 & 1.0032 & 1.0057\\
\end{tabular}
\end{ruledtabular}
\end{table}

The discrepancies of a few parts in a thousand arise from higher orders in the wall height. For a single realization, the harmonics contain triads with $k_1+k_2=k_3$, which allow a cubic correction that changes sign when the wall profile is reversed. To cancel this correction, we also solve for the reversed wall $-d$ at $\xi T=1$, $0.35$, and $0.1$. Averaging over the two signs brings the drag within $1.1\times10^{-3}$ of the second-order prediction and the lost width within $5\times10^{-4}$ at all three temperatures. Halving the height also reduces every discrepancy, by factors between about two and eight.

\subsection{Steep walls}\label{app:steep}

\begin{table}[!htbp]
\caption{Steep walls at neutrality. The drag is relative to its value at second order in the height, and the width to $ka^2/2$. The classical values are those of a Stokes fluid and of an Ohmic conductor with the same outline. We omit the equilibrium at $k=6T$ and $ka=0.9$ because its Einstein defect exceeds our bound.}
\label{tab:steep}
\begin{ruledtabular}
\begin{tabular}{cccccc}
 & \multicolumn{3}{c}{Drag} & \multicolumn{2}{c}{Width}\\
$ka$ & $k=2T$ & $k=6T$ & Stokes & $k=2T$, $6T$ & Ohmic\\
\hline
0.05 & 1.002 & 1.001 & 1.002 & 0.9993, 0.9992 & 0.9994\\
0.30 & 1.058 & 1.027 & 1.060 & 0.9783, 0.9782 & 0.9784\\
0.60 & 1.286 & 1.122 & 1.306 & 0.9224, 0.9222 & 0.9225\\
0.75 & 1.546 & 1.211 & 1.610 & 0.8873, 0.8871 & 0.8873\\
0.90 & 2.096 & --- & 2.348 & 0.8502, --- & 0.8502\\
\end{tabular}
\end{ruledtabular}
\end{table}

For the steep sinusoidal walls $a\cos kx$, we take $W=6/T$ at both $k=2T$ and $k=6T$. To obtain the classical curves in Fig.~\ref{fig:walls}(b), we compute the drag by solving the Stokes equations with a free-traction wall and the lost electrical width by solving Laplace's equation on the same outline. We normalize each by its second-order value. The drag grows more slowly beyond its quadratic prediction at the finer pitch, while the normalized widths remain close to their classical values (Tab.~\ref{tab:steep}).

\subsection{Nonzero density}\label{app:density}

At $\mu/T=5$, we compare the drag $\Gamma_{UU}$ and obstruction $\Gamma_{JJ}$ extracted from the simulations with the viscous drag $\eta k^3a^2$ and classical obstruction $g_F^2ka^2/2$, respectively (Fig.~\ref{fig:density}(a)). The strips have $WT=6$ and $aT=0.003$ except at $k=2T$, where $aT=0.05$. For $k\geq4T$, the drag agrees with the prediction of Eqs.~\eqref{eq:strip} and~\eqref{eq:spectrum} to $1.4\times10^{-4}$. At $k=2T$, where the slope reaches $ka=0.1$, the drag exceeds the prediction by $0.6\%$, the same excess as for a viscous fluid at this slope. The obstruction of the incoherent current stays within $1\%$ of its classical value. Varying the horizon grid changes both coefficients by less than $2\times10^{-5}$, while coarser equilibria change $\Gamma_{UU}$ by at most $2\times10^{-4}$ and $\Gamma_{JJ}$ by at most $10^{-4}$.

To test the predicted crossing at fixed density (Fig.~\ref{fig:density}(b)), we take two channels of width $W=6/T_0$ with ripples of the same height and wave numbers $8T_0$ and $16T_0$. The clean spectrum predicts that the ratio of the excess resistance of the finer ripple to that of the coarser one rises from $0.21$ at $T_0$ to $1.58$ at $2T_0$. In units with $T_0=g_F^2=1$, we tune the chemical potential of each equilibrium until its mean density matches that of the clean strip at $\mu=5T_0$ to a relative error of $2\times10^{-9}$. We then apply a uniform isothermal electric field and solve for the integrated current, from which we obtain the excess resistance per unit length in Tab.~\ref{tab:res}, divided by $a^2$.

\begin{table}[!htbp]
\caption{Excess resistance $r_k/a^2$ per unit length at $aT_0=0.003$, in units of $g_F^2T_0^3$, from the clean spectrum and from Einstein--Maxwell channel simulations. The residual is the relative difference.}
\label{tab:res}
\begin{ruledtabular}
\begin{tabular}{rrrrr}
$T/T_0$ & $k/T_0$ & Clean & Simulation & Residual (\%) \\
\hline
 1.00 & 8 & 0.161131 & 0.161041 & $-0.056$ \\
 1.00 & 16 & 0.033630 & 0.033625 & $-0.017$ \\
 1.60 & 8 & 0.824274 & 0.823162 & $-0.135$ \\
 1.60 & 16 & 0.745092 & 0.744173 & $-0.123$ \\
 1.65 & 8 & 0.916231 & 0.914917 & $-0.143$ \\
 1.65 & 16 & 0.900450 & 0.899158 & $-0.144$ \\
 1.67 & 8 & 0.954697 & 0.953309 & $-0.145$ \\
 1.67 & 16 & 0.969084 & 0.967404 & $-0.173$ \\
 1.80 & 8 & 1.228751 & 1.226704 & $-0.167$ \\
 1.80 & 16 & 1.512879 & 1.509652 & $-0.213$ \\
 2.00 & 8 & 1.731029 & 1.727674 & $-0.194$ \\
 2.00 & 16 & 2.736573 & 2.727917 & $-0.316$ \\
\end{tabular}
\end{ruledtabular}
\end{table}

To check the effect of the ripple height, we repeat the comparison at the highest temperature with half the height, tuning the density independently. The discrepancies fall by about a factor of four, consistent with a correction to the resistance of order $a^4$, since translating a single sinusoid by half a period reverses the sign of $a$. Raising the polynomial order of the equilibrium from 12 to 14 changes the four discrepancies by at most $0.010$ percentage points. Extrapolating to zero height leaves a discrepancy of $0.002\%$ in both cases. In the resolved channels (Tab.~\ref{tab:res}), the finer ripple gives the larger excess resistance at $1.67T_0$ and the smaller one at $1.65T_0$, bracketing the crossing at $1.661T_0$ predicted from the clean spectrum.

\bibliography{references}

\end{document}